# The Consensus Trap:
# LLM-Driven Algorithmic Trading, Crowding, and Fragility in Digital Asset Markets

**YIYAO YANG**
**YYANG058@e.ntu.edu.sg**
**0009-0001-8693-4888**
**College of Computing and Data Science, Nanyang Technological University, Singapore**

## Abstract

Institutional traders increasingly deploy foundation large language models (LLMs) to parse real-time news and execute low-latency algorithmic strategies, yet shared model architectures risk synchronizing order flows across the market. Exploiting the public launch of GPT-4 as an exogenous shock in a $24/7$ digital asset market free of trading halts, we employ a triple-difference (DDD) design across 20 major digital assets, comparing news-intensive to news-sparse digital assets during acute information arrivals. We uncover a fundamental efficiency–fragility trade-off: while foundation LLMs compress effective bid-ask spreads and accelerate intraday price discovery during news shocks, they simultaneously trigger a $48.30\%$ surge in intraday flash-crash tail risk. Using explainable machine learning, including Extreme Gradient Boosting (XGBoost) and Shapley Additive Explanations (SHAP), along with non-parametric bootstrap mediation, we show that non-linear cross-asset algorithmic crowding mediates $47.22\%$ of the tail-risk amplification, whereas granular order splitting acts as a benign liquidity-provision mechanism. At the systemic level, unsupervised regime-switching and network structure analyses reveal that AI-driven synchronization increases latent contagion-regime occupancy, intensifies cross-group return co-movement, and expands multi-asset co-crash breadth by $54.57\%$. These findings remain robust to macroeconomic confounders, placebo falsifications, and alternative microstructure specifications. Finally, a friction-adjusted out-of-sample backtest demonstrates that conditioning market-making exposure on real-time crowding signals substantially mitigates flash-crash drawdowns. Overall, model homogeneity in AI trading acts as a novel channel of endogenous systemic fragility, underscoring the need for crowding-aware risk controls.

## Keywords

Large Language Models (LLMs); Algorithmic Crowding; Market Microstructure; Flash-Crash Tail Risk; Systemic Contagion; Digital Asset Markets

## I. Introduction

The rapid uptake of foundational LLMs in quantitative trading is a structural change in how financial intermediation works (Lopez-Lira & Tang, 2023; Hansen & Kazinnik, 2023). Instead of the traditional approach of using a bespoke rule set tuned to a particular firm's historical data, institutional market participants increasingly use a narrow range of general-purpose foundation models to ingest news, extract sentiment, and trigger low-latency orders (Chen et al., 2022). This is clearly a huge step forward in information efficiency, reducing the friction of text processing. The flip side is the emergence of a new form of algorithmic monoculture in which different desks process the same public information through the same model weights and architecture (Kleinberg & Raghavan, 2021). If a range of institutions follows the same AI-driven trading rules, then a piece of real-time news is likely to synchronize order flow across the market. It raises a fundamental question about asset pricing and financial stability. Does the use of foundation AI actually improve market quality, or has it created an endogenous channel of liquidity fragility and systemic tail risk?

Classical market microstructure theory would suggest that faster information processing by informed arbitrageurs leads to narrower bid-ask spreads and faster price discovery (Kyle, 1985; Glosten & Milgrom, 1985). The prediction has been borne out in the early days of algorithmic and high-frequency trading (HFT), where early waves of such activity generally improved liquidity and intraday pricing efficiency under normal market conditions (Hendershott et al., 2011; Brogaard et al., 2014). A parallel literature on endogenous liquidity dry-ups and flash crashes cautions that when a large number of correlated trading strategies are simultaneously deployed, they can easily overwhelm market-making capacity in the face of an acute information shock, leading to self-reinforcing order imbalances and very severe price dislocations (Brunnermeier & Pedersen, 2009; Kirilenko et al., 2017; Menkveld, 2016). More recent work on AI-driven pricing suggests that RL and foundation models can spontaneously coordinate on correlated strategies without explicit communication, which can significantly amplify tail volatility under an out-of-distribution (OOD) shock (Calvano et al., 2020; Dou et al., 2023). However, rigorous empirical evidence of the efficiency–fragility trade-off in live financial markets remains elusive. This gap is primarily driven by the absence of sharp exogenous variation in AI adoption, alongside institutional confounding factors inherent to traditional equity markets—such as circuit breakers, dark pools, and overnight trading halts.

We overcome these empirical difficulties by using the global crypto market as a high-frequency, 24/7 natural laboratory and using the public release of OpenAI’s GPT-4 on March 14th, 2023, as an exogenous shock to institutional LLM capability. The crypto markets are an ideal empirical setting for three reasons. First, they are 24/7 markets with no circuit breakers or trading halts, so price dislocations and liquidity spirals can occur in a very clean way (Makarov & Schoar, 2019; Liu & Tsyvinski, 2021). Second, crypto asset prices are extremely sensitive to unstructured, high-velocity narrative shocks, including regulatory news, protocol upgrades, macro releases, etc., making them ideal for automated LLM news-parsing pipelines. Third, the release of GPT-4 was a very discrete, unanticipated jump in zero-shot financial reasoning and real-time text processing (Bubeck et al., 2023; Lopez-Lira & Tang, 2023), and it was immediately reflected in the rapid deployment of the technology by institutional crypto-native algorithmic funds.

To isolate the causal impact of foundation LLM adoption from broader market trends unfolding at the same time, we built a high-frequency trade-and-order-flow panel across 20 major digital assets and ran a triple difference (DDD) identification strategy. We examine the impact on intraday market quality and tail risk both pre- and post-GPT-4, across news-intensive and news-sparse assets, and during periods of acute information arrival relative to calm baseline hours. The approach accounts for asset-specific microstructure, common macro shocks, and baseline intraday seasonality to isolate the effect of AI-driven news execution when foundation models are actively processing narrative shocks.

Our empirical work reveals an efficiency-fragility trade-off at the heart of AI-mediated markets. On the efficiency side, the adoption of foundation LLMS leads to a dramatic improvement in baseline liquidity and information efficiency during periods of acute news: effective bid- ask spreads are much narrower and intraday price discovery is significantly faster, with LLM- enabled traders incorporating the public information into prices much more rapidly than their legacy algorithm counterparts. On the fragility side, however, this efficiency gain is at the cost of a very substantial increase in tail instability. Intraday flash crash tail risk, as measured by the magnitude of extreme downward price dislocations and the intensity of downside jumps, increases for news-intensive assets during information shocks following the launch of GPT-4. Falsification tests using placebo shock dates, alternative liquidity metrics, and non-news volume spikes confirm that the amplification of tail risk is specifically attributable to the automated processing of narrative content rather than general volatility clustering. To understand the underlying micro-mechanisms driving this duality, we combine explainable machine learning (XGBoost with SHAP feature attributions) with entity-demeaned nonparametric bootstrap mediation analysis. Rather than treating AI trading as a black box, we decompose the order flow dynamics into two distinct behavioral channels: cross- asset algorithmic crowding, the presence of synchronized directional order flow imbalances across a set of correlated assets, and granular order splitting, the high-frequency slicing of a parent order into several smaller child orders. Our mediation framework shows that non-linear cross-asset algorithmic crowding is responsible for a large portion of the post-GPT-4 surge in flash crash tail risk. It works through sharp threshold effects as synchronized order imbalance crosses market makers' inventory limits. Granular order splitting, by contrast, is a benign liquidity-provision mechanism that reduces price impact, showing that systemic fragility stems from model-induced directional synchronization rather than execution speed.

We then take our analysis from the microstructure of individual assets to systemic market stability, using unsupervised Gaussian Mixture regime-switching models and dynamic correlation network topology. AI-driven algorithmic synchronization fundamentally changes cross-market contagion. After foundation LLM adoption, the market spends a much larger share of time in latent high-volatility crisis regimes, cross-asset return co-movement during news shocks increases, and the number of simultaneous multi-asset flash crashes also rises. To establish the economic significance of these findings for market participants and liquidity providers, we conduct a friction-adjusted out-of-sample backtest and show that conditioning automated market-making inventory exposure on real-time algorithmic crowding signals substantially reduces flash-crash drawdowns without losing normal-time spread capture.

The study's novelty lies in addressing four interrelated research gaps. First, whilst the existing literature on Generative AI (GenAI) in finance has been overwhelmingly concerned with return predictability and sentiment extraction (Lopez- Lira & Tang, 2023; Hansen & Kazinnik, 2023; Chen et al., 2022), we offer the first causal evidence of how the deployment of institutional foundation LLMS alters the intraday market microstructure, identifying a state-dependent efficiency-fragility trade- off whereby spreads are compressed during periods of acute information shocks but at the same time the downside tail risk is dramatically amplified. Second, we open the behavioral black box of AI trading by combining an econometric mediation approach with explainable machine learning (Mullainathan & Spiess, 2017; Lundberg & Lee, 2017) to show that it is non- linear cross- asset algorithmic crowding rather than granular order splitting that is the primary transmission mechanism leading to endogenous liquidity dry- ups and flash crashes. Third, we extend the classical theories of liquidity spirals and flash crashes (Brunnermeier & Pedersen, 2009; Menkveld, 2016; Kirilenko et al., 2017) to the AI homogenised market by providing the first live market empirical validation of algorithmic synchronisation models (Calvano et al., 2020; Dou et al., 2023) and demonstrating how the homogeneity of foundation models leads to the propagation of information shocks from news intensive hubs into a market wide contagion across the peripheral, news sparse assets. Fourth, from a practical and risk management perspective, we take the econometric and machine learning findings and turn them into a friction-adjusted, out-of-sample tail risk hedging rule, proving that real-time monitoring of AI crowding signals allows liquidity providers to effectively hedge against the extreme adverse selection losses that they will incur during periods of acute market dislocation. Altogether, these four contributions form a coherent bridge between the micro mechanics of algorithmic order flow, the macro dynamics of systemic contagion, and the practical application of market maker risk management in the GenAI era.

## II. Research Question

**Research Question 1 (High-Frequency Microstructure Shocks and Causal Identification):**

How does the widespread adoption of Large Language Models (LLMs) and AI-driven trading algorithms affect market liquidity, price discovery efficiency, and systemic fragility in modern financial markets?

**Research Question 2 (Non-Linear Mechanism Attribution and Mediation Decomposition):**

Does cross-asset algorithmic crowding and synchronized order-splitting mediate the impact of foundation LLM adoption on intraday tail flash-crash risk during acute information shocks?

**Research Question 3 (Cross-Asset Systemic Contagion and Network Structure Evolution):**

Does LLM-driven algorithmic crowding amplify cross-asset return co-movement and downside contagion from news-intensive assets to the broader digital asset market?

**Research Question 4 (Identification Falsification, Robustness, and Economic Significance):**

Are LLM-induced tail risks robust to concurrent macro shocks and microstructure noise, and can AI-crowding signals generate economically significant hedging gains for liquidity providers?

# III. Dataset

To examine how foundation LLMs reshape intraday market microstructure, we obtain granular, 1-minute high-frequency spot market data from the official Binance Historical Market Data repository (Binance Data Collection, 2024; GitHub, n.d.). Digital asset markets provide an ideal empirical laboratory because they operate continuously 24/7 without circuit breakers, overnight trading halts, or market-maker designation rules that could otherwise obscure real-time algorithmic reactions to breaking news. Our sample covers a balanced 30-day event window spanning February 28, 2023, to March 29, 2023, 15 days prior to and 15 days following the official release of GPT-4 on March 14, 2023 (17:00 UTC). We select 20 major USDT-denominated spot trading pairs and partition them into two equal-sized groups based on media coverage and institutional attention:

**(1) News-Intensive Treatment Group (10 assets):** Major Layer-1 protocols and high-media-visibility digital assets (BTCUSDT, ETHUSDT, SOLUSDT, BNBUSDT, XRPUSDT, ADAUSDT, DOGEUSDT, AVAXUSDT, MATICUSDT, and LINKUSDT).

**(2) News-Sparse Control Group (10 assets):** Legacy and infrastructure-oriented digital assets characterized by substantially lower daily news flow (LTCUSDT, ATOMUSDT, UNIUSDT, ETCUSDT, XLMUSDT, FILUSDT, TRXUSDT, ALGOUSDT, VETUSDT, and ICPUSDT).

From the raw 1-minute Kline archives, we obtain bar-level open, high, low, and close prices, base and quote (USDT) volumes, total trade count, and buyer-initiated taker volume. After cleaning and aligning the timestamps to Coordinated Universal Time (UTC), the raw high-frequency dataset comprises $862,400$ asset-minute observations. Aggregating these minute-level microstructure metrics, effective spread proxies, Amihud illiquidity, order flow imbalance, algorithmic order splitting intensity, cross-asset order flow crowding, intraday price discovery efficiency $-|AR(1)|$, and worst minute tail crash risk, to the [Asset $\times$ Hour] level gives us a final panel of $14,360$ asset-hour observations across the 20 assets ($N = 14,360$).

# IV. Methodology

## (IV.1) Data and Variable Construction

We obtain 1-minute high-frequency spot candlestick and order-flow data from Binance for 20 major digital assets over a 30-day event window (February 28 to March 29, 2023) centered on the official GPT-4 release on March 14, 2023, at 17:00 UTC ($h_0$). For each asset $i$ and minute $t$, we compute 1-minute percentage returns from closing prices as

$$r_{i,t} = \frac{(P_{i,t} - P_{i,t-1})}{P_{i,t-1}}$$

where $P_{i,t}$ denotes the closing spot price of asset $i$ at the end of minute $t$, and aggregate the $862,400$ minute-level observations into $14,360$ asset-hour $(i, h)$ panel observations, defining each variable as follows:

- **Effective Bid-Ask Spread Proxy ($HLSpread_{i,h}$):**

  Captures intraday market liquidity via the hourly mean of the high-low relative spread proxy,

  $$HLSpread_{i,h} = \frac{1}{|T_{i,h}|} \sum_{t \in T_{i,h}} \frac{H_{i,t} - L_{i,t}}{\frac{(H_{i,t} + L_{i,t})}{2}},$$

  where $H_{i,t}$ and $L_{i,t}$ denote the highest and lowest executed spot prices of asset $i$ during minute $t$, respectively, and $T_{i,h}$ is the set of valid 1-minute observations in hour $h$.

- **Amihud Illiquidity Ratio ($Amihud_{i,h}$):**

  Measures price impact per million dollars of quote volume as

  $$Amihud_{i,h} = \frac{1}{|T_{i,h}|} \sum_{t \in T_{i,h}} \frac{|r_{i,t}|}{\frac{QuoteVol_{i,t}}{10^6}},$$

  where $QuoteVol_{i,t}$ denotes the dollar-denominated quote volume (in USDT) of asset $i$ in minute $t$.

- **Price Discovery Efficiency ($PriceDisc_{i,h}$) :**

  Measured as the negative absolute first-order return autocorrelation within each asset-hour

  $$PriceDisc_{i,h} = -|Corr(r_{i,t}, r_{i,t-1})| = -\left|\frac{\sum_{t \in T_{i,h}} (r_{i,t} - \bar{r}_{i,h})(r_{i,t-1} - \bar{r}_{i,h})}{\sum_{t \in T_{i,h}} (r_{i,t} - \bar{r}_{i,h})^2}\right|,$$

  requiring $|T_{i,h}| \geq 20$ valid 1-minute return observations with $Var(r_{i,t}) > 0$ per hour, where values closer to zero reflect faster incorporation of new information and weaker short-horizon return predictability.

- **Intraday Tail Flash-Crash Risk ($TailCrashRisk_{i,h}$):**

  Measures systemic fragility via the magnitude of the sharpest single-minute price drop within hour $h$, defined as

  $$TailCrashRisk_{i,h} = -\min_{t \in T_{i,h}} (r_{i,t}).$$

- **Realized Hourly Volatility ($Volatility_{i,h}$):**

  Constructed as the within-hour sample standard deviation of 1-minute returns,

  $$Volatility_{i,h} = \sqrt{\frac{1}{|T_{i,h}| - 1} \sum_{t=1}^{|T_{i,h}|} (r_{i,t} - \bar{r}_{i,h})^2},$$

  where $\bar{r}_{i,h}$ denotes the mean 1-minute return and $|T_{i,h}|$ is the number of valid 1-minute return observations in hour $h$ ($|T_{i,h}| = 60$, or $|T_{i,h}| = 59$ in the initial trading hour of each daily file).

- **Algorithmic Order-Splitting Intensity ($OrderSplitting_{i,h}$):**

  Defined as the hourly mean of trade count per $\$10,000$ of quote volume to capture automated order slicing

  $$OrderSplitting_{i,h} = \frac{1}{|T_{i,h}|} \sum_{t \in T_{i,h}} \frac{Trades_{i,t}}{\frac{QuoteVol_{i,t}}{10^4}},$$

  where $Trades_{i,t}$ is the number of executed spot trades, and $QuoteVol_{i,t}$ is the USDT-denominated quote volume for asset $i$ in minute $t$.

- **Cross-Asset Algorithmic Crowding ($AlgoCrowding_h$):**

  Measured as the negative hourly mean of cross-sectional standard deviation in normalized order flow imbalance,

  $$AlgoCrowding_h = -\frac{1}{|T_h|} \sum_{t \in T_h} SD_i(OFI_{i,t}),$$

  where

  $$OFI_{i,t} = \frac{2TakerBuyVol_{i,t} - TotalVol_{i,t}}{TotalVol_{i,t}}.$$

  Here, $OFI_{i,t} \in [-1, 1]$ is the normalized order flow imbalance for asset $i$ in minute $t$, $TakerBuyVol_{i,t}$ is the buyer-initiated base-asset volume, $TotalVol_{i,t}$ is the total executed base-asset volume, $SD_i(\cdot)$ denotes the cross-sectional standard deviation across the $20$ assets in minute $t$, and $T_h$ is the set of valid 1-minute observations in hour $h$.

  Besides, we also compute the hourly mean absolute order flow imbalance as

  $$|OFI|_{i,h} = \frac{1}{|T_{i,h}|} \sum_{t \in T_{i,h}} |OFI_{i,t}|.$$

- **Post-Release Indicator ($Post_h$):**

  A binary time indicator defined as

  $$Post_h = I(h \geq h_0),$$

  where $I(\cdot)$ is the indicator function and $h_0$ denotes the official GPT-4 release timestamp (March 14, 2023, 17:00 UTC), taking a value of one for all hourly timestamps at or after $h_0$ and zero otherwise.

- **News-Intensive Indicator ($NewsIntensive_i$):**

  A binary cross-sectional indicator defined as

  $$NewsIntensive_i = I(i \in I_{News}),$$

where $I(\cdot)$ is the indicator function, taking a value of one for the $10$ high-media-coverage treatment assets

$$I_{News} = \{BTC, ETH, SOL, BNB, XRP, ADA, DOGE, AVAX, MATIC, LINK\}),$$

and zero for the $10$ news-sparse control assets

$$I_{Sparse} = \{LTC, ATOM, UNI, ETC, XLM, FIL, TRX, ALGO, VET, ICP\}.$$

- **Information-Arrival Shock Indicator ($Shock_{i,h}$):** A binary shock indicator derived asset-by-asset from realized volatility, defined as

  $$Shock_{i,h} = I\left(Volatility_{i,h} \geq Q_{0.85,i}\right),$$

  where $I(\cdot)$ is the indicator function and $Q_{0.85,i}$ denotes asset $i$'s sample-wide $85$th percentile of $Volatility_{i,h}$, taking a value of one during top-$15\%$ volatility hours ($Volatility_{i,h} \geq Q_{0.85,i}$) and zero otherwise.

- **Cross-Group Return Correlation ($CrossCorr_h$):** Measures intraday return comovement between news-intensive and news-sparse assets within hour $h$, defined as the pairwise average of within-hour 1-minute return correlations across all $N_1 \times N_2$ cross-group asset pairs:

  $$CrossCorr_h = \frac{1}{N_1 N_2} \sum_{i \in I_{News}} \sum_{j \in I_{Sparse}} Corr_{t \in T_h}(r_{i,t}, r_{j,t}),$$

  where $N_1 = |I_{News}| = 10$ and $N_2 = |I_{Sparse}| = 10$ denote the number of assets in the news-intensive and news-sparse groups, respectively, and $Corr_{t \in T_h}(r_{i,t}, r_{j,t})$ is the Pearson correlation between 1-minute returns of asset $i$ and asset $j$ over the valid trading minutes $T_h$ in hour $h$.

- **News-Intensive Portfolio Tail Drop ($LeaderDrop_h$):**

  Captures acute downward price dislocations among flagship news-sensitive assets, defined as the magnitude of the sharpest single-minute equal-weighted portfolio return drop across the $N_1 = 10$ news-intensive assets within hour $h$:

  $$LeaderDrop_h = -\min_{t \in T_h} \left( \frac{1}{N_1} \sum_{i \in I_{News}} r_{i,t} \right).$$

- **News-Sparse Portfolio Tail Drop ($SparseDrop_h$):**
  Measures synchronous downward price shocks across low-media-coverage control assets, defined analogously as the sharpest single-minute equal-weighted portfolio return drop across the $N_2 = 10$ news-sparse assets within hour $h$:

$$SparseDrop_h = -\min_{t \in T_h} \left( \frac{1}{N_2} \sum_{j \in I_{Sparse}} r_{j,t} \right).$$

- **Cross-Market Co-Crash Breadth ($CoCrashBreadth_h$):**
  Quantifies the breadth of contagion into news-sparse assets during hour $h$, defined as the fraction of the $N_2 = 10$ news-sparse assets experiencing at least one extreme single-minute downward price jump worse than $-40$ basis points ($-0.004$) within hour $h$:

  $$CoCrashBreadth_h = \frac{1}{N_2} \sum_{j \in I_{Sparse}} I\left( \min_{t \in T_h} r_{j,t} < -0.004 \right),$$

  where $I(\cdot)$ is the indicator function taking a value of one if asset $j$'s worst 1-minute return in hour $h$ falls below $-0.004$, and zero otherwise.

- **Pseudo-Post Placebo Indicator ($FakePost_h$):** A binary indicator equal to $1$ for hourly intervals on or after a falsified mid-sample shock date of March 5, 2023 (17:00 UTC) and $0$ before that timestamp within the restricted, uncontaminated pre-Silicon Valley Bank (SVB) sample window (February 28 to March 9, 2023), used to test the parallel-trends assumption before both the SVB collapse and the GPT-4 release.

## (IV.2) Research Design Overview and Implementation Pipeline

To empirically examine the market microstructure implications, behavioral transmission channels, systemic spillover dynamics, and the economic validity of adopting LLMs in financial markets, our research design is split into four interlocking methodological sections (Figure 1). Section (IV.3) sets up our baseline causal identification strategy using high-frequency two-way fixed effects DID and DDD regressions around the GPT-4 launch to assess unconditional and information-shock-conditional changes in liquidity, price discovery efficiency, and tail fragility. Section (IV.4) then augments these linear specifications with Extreme Gradient Boosting (XGBoost)-Shapley Additive Explanations (SHAP) (explainable gradient-boosted decision trees), out-of-sample tail classification, and non-parametric bootstrap mediation decomposition to identify the nonlinear mechanisms driving flash-crash amplification. Section (IV.5) takes the analysis from the individual asset level to the market as a whole by utilizing Gaussian Mixture regime-switching models, Isolation Forests for anomaly detection, and correlation network topology to measure cross-asset contagion. Section (IV.6) provides internal identification and practical relevance through macroeconomic confounding exclusions, Monte Carlo permutation tests, multidimensional robustness checks, and an out-of-sample liquidity provider tail-hedging backtest. All of the econometric estimation, machine learning models, network analysis, and empirical results in this paper are carried out in Python (Table 1).

**Figure 1**
*Empirical Research Design for Assessing the Market Impact of LLM Adoption in Financial Markets*

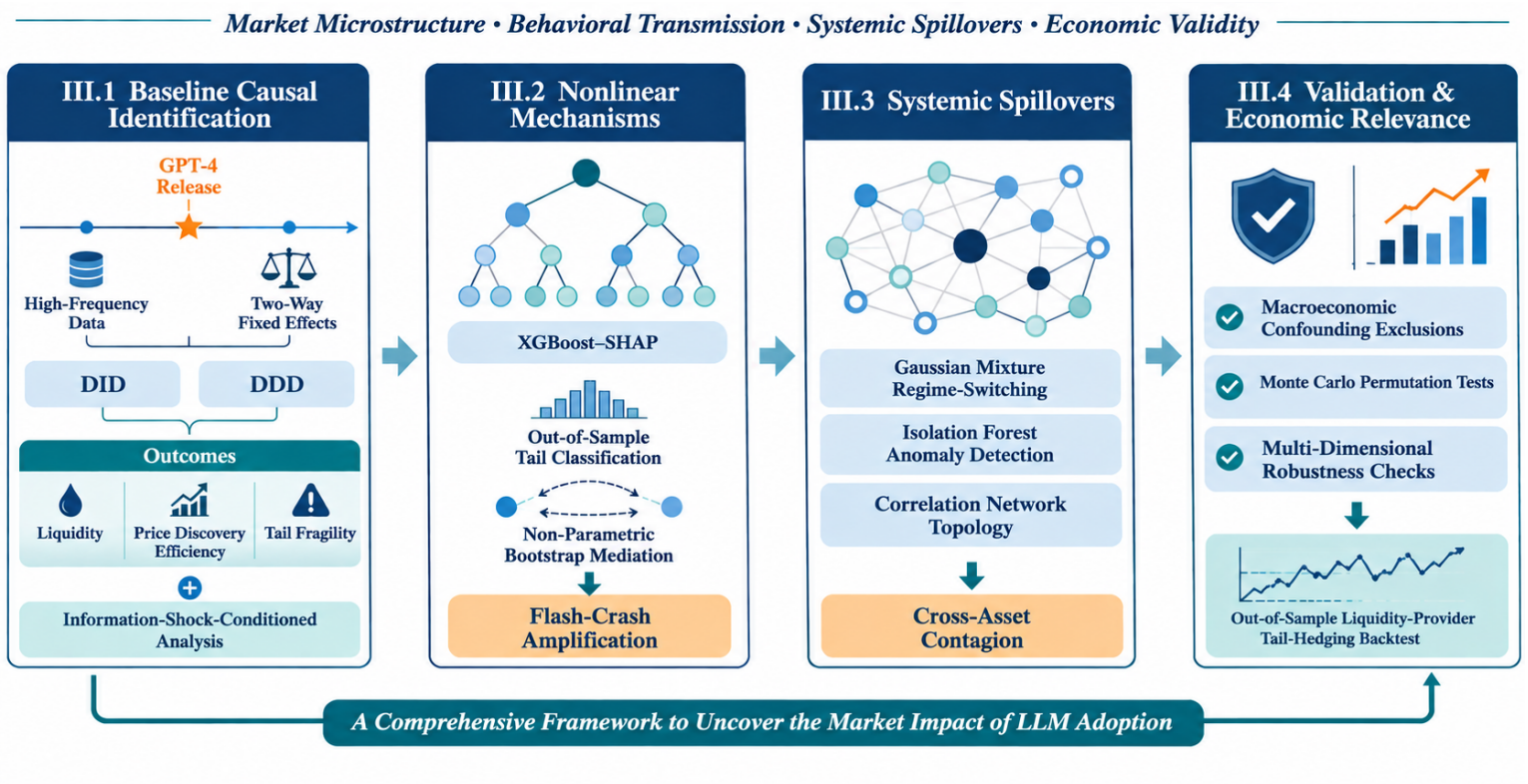

**Table 1**
*Empirical Methodology Pipeline and Python Library*

| Section | Methodology Stage | Python Library |
| --- | --- | --- |
| Research Question 1 | High-Frequency Data Ingestion & Parallel Retrieval | - concurrent.futures<br>- pandas<br>- tqdm |
| | Microstructure & Price Discovery Metric Construction | - pandas<br>- numpy |
| | Univariate Pre and Post Comparison & Descriptive Statistics | - scipy.stats<br>- pandas |
| | Two-Way Fixed-Effects DID & DDD Regressions | - linearmodels. panel |
| | Intraday Event-Study Dynamics ($-24h$ to $+24h$) | - linearmodels.panel<br>- pandas |
| | Multi-Panel Econometric & Microstructure Visualization | - matplotlib.pyplot<br>- seaborn |
| Research Question 2 | Panel Data Reconstruction & Lagged Feature Engineering | - concurrent.features<br>- pandas<br>- numpy |
| | Out-of-Sample Non-Linear Tail Risk Modeling<br>(5-Fold Asset-Grouped Cross-Validation (CV)) | - xgboost<br>- sklearn.model_selection<br>- sklearn.metrics |
| | Explainable AI (SHAP) Feature Attribution & Interaction Analysis | - shap<br>- numpy<br>- pandas |
| | Out-of-Sample Extreme Flash-Crash Binary Classification | - xgboost<br>- sklearn.model_selection<br>- sklearn.metrics |
| | Entity-Demeaned Non-Parametric Bootstrap Mediation Decomposition (1,000 Runs) | - numpy<br>- pandas |
| | Multi-Panel SHAP Attribution & Non-Linear Dependence Visualization | - matplotlib.pyplot<br>- seaborn |
| Research Question 3 | High-Frequency Return & OFI Matrix Alignment | - concurrent.futures<br>- pandas<br>- numpy |
| | Hourly Systemic Contagion & Co-Crash Feature Construction | - pandas<br>- numpy |
| | Gaussian Mixture Latent Contagion Regime Clustering | - sklearn.mixture<br>-sklearn.preprocessing<br>- numpy |
| | Isolation Forest Multi-Asset Tail Dislocation Anomaly Detection | - sklearn.ensemble<br>- sklearn.preprocessing<br>- numpy |
| | Cross-Asset Correlation Graph Topology & Pre/Post Hypothesis Testing | - networkx<br>- scipy.stats<br>- pandas |
| | Multi-Panel Contagion Network, Regime Evolution & Anomaly Visualization | - matplotlib.pyplot<br>- seaborn<br>- networkx |
| Research Question 4 | High-Frequency Panel & Multi-Horizon Bar Aggregation (1-Min & 5-Min) | - concurrent.futures<br>- pandas<br>- numpy |
| | SVB Macro-Crisis Exclusion & Saturated Pre-SVB Temporal Placebo | - linearmodels.panel<br>- pandas |
| | Two-Way Demeaned Monte Carlo Permutation Test (300 Runs) | - numpy<br>- pandas |
| | Dynamic Lead–Lag Effects & Diffusion Sub-Period Analysis | - linearmodels.panel<br>- numpy<br>- pandas |
| | Alternative Specifications, Two-Way Clustering, LPM & Asymmetry Checks | - linearmodels.panel<br>- pandas<br>- numpy |
| | Friction-Adjusted Out-of-Sample Tail-Hedging Backtest & Parameter Grid | - xgboost<br>-sklearn.model_selection<br>- numpy<br>- pandas |
| | Multi-Panel Falsification, Event-Study & Strategy Heatmap Visualization | - matplotlib.pyplot<br>- seaborn |

*Note.* Programming Tool: Python Programming Language

## (IV.3) Methodology of High-Frequency Microstructure Shocks and Causal Identification

For Research Question 1 (Figure 2), to empirically assess the impact of the widespread deployment of foundation LLMs and AI-powered trading algorithms on market liquidity, price discovery efficiency, and systemic fragility, we conduct a high-frequency quasi-natural experiment around the public release of GPT-4 on March 14th, 2023. Because crypto markets are 24/7 and have no market open and close times or centralized opening/closing auctions, they provide an ideal empirical setting to isolate the market's real-time reaction to an unstructured information shock on an intraday horizon. We collect 1-minute high-frequency OHLCV (open, high, low, close, volume) and order flow tick data from Binance Spot for $N = 20$ of the largest digital assets over a symmetric 30-day event window (February 28th 2023 to March 29th 2023), which includes 15 days pre and 15 days post the official launch time at 17:00 UTC ($h_0$), and then aggregate these intraday observations to the asset-hour ($i \times h$) level for our panel regressions.

To establish causal identification, we exploit cross-sectional heterogeneity in asset-level media coverage and unstructured-text sensitivity, combined with the exogenous timing of the GPT-4 release. Formally, we define the post-event regime indicator and the treatment-group assignment indicator as

$$Post_h = I(h \geq h_0),$$

$$NewsIntensive_i = I(i \in I_{News}),$$

where $Post_h = 1$ indicates the point at which advanced reasoning and multimodal capabilities are available via the GPT-4 interface and API, $I_{News}$ denotes the News-Intensive treatment group consisting of 10 high media coverage Layer-1 and flagship digital assets (BTC, ETH, SOL, BNB, XRP, ADA, DOGE, AVAX, MATIC and LINK) whose price action is very much driven by the news flow. $I_{Sparse}$ is the complementary group of legacy and infrastructure control digital assets (LTC, ATOM, UNI, ETC, XLM, FIL, TRX, ALGO, VET, and ICP) with significantly lower daily unstructured news volume.

We construct our core market microstructure, price discovery, and systemic fragility outcomes at the 1-minute frequency ($t$) before aggregating them over the set of active trading minutes $T_{i,h}$ within each asset-hour $(i, h)$ ($|T_{i,h}| \leq 60$). For market liquidity, we measure the effective bid-ask spread proxy ($HLSpread_{i,h}$) and the Amihud illiquidity ratio ($Amihud_{i,h}$) to capture transaction costs and absolute price impact per $1 million of quote volume:

$$HLSpread_{i,h} = \frac{1}{|T_{i,h}|} \sum_{\tau \in T_{i,h}} \frac{H_{i,t} - L_{i,t}}{\frac{(H_{i,t} + L_{i,t})}{2}},$$

$$Amihud_{i,h} = \frac{1}{|T_{i,h}|} \sum_{\tau \in T_{i,h}} \frac{|r_{i,t}|}{\frac{QuoteVol_{i,t}}{10^6}},$$

where

$$r_{i,t} = \frac{P_{i,t} - P_{i,t-1}}{P_{i,t-1}}$$

is the 1-minute close-to-close return. For intraday price discovery efficiency ($PriceDisc_{i,h}$), we compute the negative absolute first-order return autocorrelation, requiring $|T_{i,h}| \geq 20$ non-missing return observations with $\sigma(r_{i,t}) > 0$, where values closer to zero indicate faster information incorporation and lower return predictability. For systemic fragility, we measure intraday tail flash-crash risk ($TailCrashRisk_{i,h}$) as the worst 1-minute downward return excursion within hour $h$ as

$$-\min_{\tau \in T_{i,h}} (r_{i,t}).$$

To account for underlying algorithmic execution mechanics and return turbulence, we construct three key microstructure controls. First, algorithmic order-splitting intensity ($OrderSplitting_{i,h}$) is defined as the hourly average number of executed trades per $\$10,000$ of quote volume, $\frac{Trades_{i,t}}{\frac{QuoteVol_{i,t}}{10^4}}$, proxying automated order-slicing behavior. Second, we compute minute-level net buyer-initiated order flow imbalance as

$$OFI_{i,t} = \frac{2 \times TakerBuyVol_{i,t} - TotalVol_{i,t}}{TotalVol_{i,t}},$$

and define cross-asset algorithmic crowding ($AlgoCrowding_h$) as the negative cross-sectional standard deviation of $OFI_{i,t}$ across all $20$ assets at minute $t$, averaged over the valid trading minutes $T_h$ within hour $h$:

$$AlgoCrowding_h = -\frac{1}{|T_h|} \sum_{t \in T_h} SD_i(OFI_{i,t}),$$

so that higher (less negative) values reflect synchronized, one-sided cross-asset order flow.

Third, we measure realized hourly volatility ($Volatility_{i,h}$) as the within-hour standard deviation of 1-minute returns.

To estimate the unconditional average treatment effect of foundation LLM adoption across routine trading hours, we specify a two-way fixed-effects DID regression:

$$Y_{i,h} = \beta_1(Post_h \times NewsIntensive_i) + X'_{i,h}\gamma + \alpha_i + \lambda_h + \varepsilon_{i,h}$$

where

$$Y_{i,h} \in \{HLSpread_{i,h}, PriceDisc_{i,h}, TailCrashRisk_{i,h}\}$$

represents each market quality outcome. The control vector $X_{i,h}$ includes $OrderSplitting_{i,h}$ and $Volatility_{i,h}$ in the liquidity and price discovery models, and replaces $Volatility_{i,h}$ with the cross-sectional interaction ($AlgoCrowding_h \times NewsIntensive_i$) in the systemic fragility model so that market-wide crowding effects are identified alongside hourly time fixed effects. Asset fixed effects ($\alpha_i$) absorb time-invariant digital asset heterogeneity, while hourly time fixed effects ($\lambda_h$) control for common macroeconomic and crypto-wide shocks, with standard errors clustered at the asset level.

Finally, as LLM-enabled trading algorithms are primarily active when there is breaking news and market turbulence, the kind of situation which requires the rapid parsing of unstructured text, unconditional DID estimates are at risk of diluting the state-dependent effects during the hours of low information. To isolate the conditional mechanism, we define an acute information-arrival shock indicator ($Shock_{i,h}$) equal to 1 during hours in the top 15% of asset-specific realized volatility and estimate a two-way fixed-effects DDD specification:

$$Y_{i,h} = \beta_1 DDD_{i,h} + \beta_2 DID_{i,h} + \beta_3 (Post_h \times Shock_{i,h}) + \beta_4 (NewsIntensive_i \times Shock_{i,h}) + X'_{i,h}\gamma + \alpha_i + \delta_h + \varepsilon_{i,h}$$

where

$$DDD_{i,h} \equiv Post_h \times NewsIntensive_i \times Shock_{i,h}$$

denotes the DDD interaction term and

$$DID_{i,h} \equiv Post_h \times NewsIntensive_i$$

denotes the baseline DID interaction term. Here, $\beta_1$ captures the differential microstructure impact of LLM adoption on news-intensive assets specifically during acute information shocks. For the liquidity and price discovery regressions, $X_{i,h}$ includes $OrderSplitting_{i,h}$ alongside the lower-order interaction terms ($DID_{i,h}$, $Post_h \times Shock_{i,h}$, and $NewsIntensive_i \times Shock_{i,h}$). For the systemic fragility specification, $X_{i,h}$ controls for $DID_{i,h}$, $OrderSplitting_{i,h}$, and the cross-asset algorithmic crowding interaction ($AlgoCrowding_h \times NewsIntensive_i$). In addition, to verify parallel pre-trends and trace high-frequency adjustment dynamics around the release timestamp, we estimate an intraday event-study model across 4-hour bins from $-24h$ to $+24h$ relative to March 14, 2023, 17:00 UTC.

**Figure 2**
*Research Design and Empirical Framework for Research Question 1*

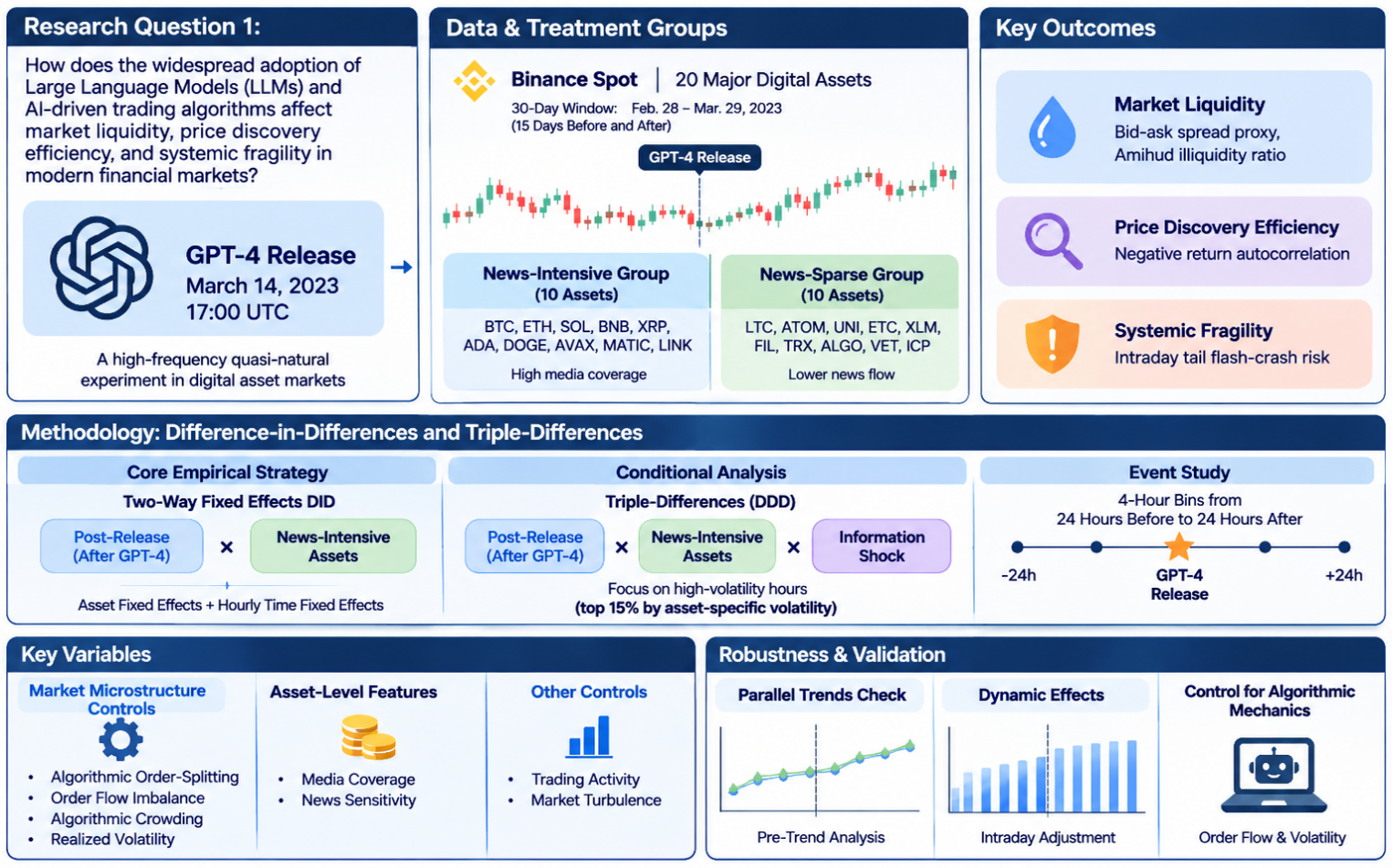

## (IV.4) Methodology of Non-Linear Mechanism Attribution and Mediation Decomposition

In the methodology for Research Question 2 (Figure 3), we identify the behavioral mechanisms through which foundation LLMs amplify systemic tail risk and test whether cross-asset algorithmic crowding and algorithmic order splitting drive the non-linear propagation of liquidity black holes. We augment our linear panel regressions with an explainable machine learning and non-parametric structural mediation approach. Because simultaneous intraday correlations among order flow, quoted spreads, and extreme downward returns risk mechanical endogeneity, we construct one-hour-lagged liquidity and microstructure predictors,

$$Z_{i,h-1} = [HLSpread_{i,h-1}, Amihud_{i,h-1}, PriceDisc_{i,h-1}]',$$

alongside contemporaneous algorithmic synchronization metrics and treatment indicators across our lagged asset-hour panel ($N = 14,340$ observations after dropping the initial hour per asset from the $14,360$ asset-hour sample).

To capture non-linear interaction effects and threshold dynamics in intraday tail flash-crash risk

$$y_{i,h} \equiv TailCrashRisk_{i,h},$$

without imposing restrictive functional-form assumptions, we approximate the conditional expectation

$$y_{i,h} = f(x_{i,h}) = \sum_{m=1}^{M} T_m(x_{i,h}),$$

using gradient-boosted decision trees (XGBoost regressor, $M = 250$ trees, max tree depth $d = 4$, learning rate $\eta = 0.05$, row and column subsampling ratios of $0.80$). Corresponding to the $P = 9$ predictors (Table 8), the feature vector is specified as

$$x_{i,h} = [Shock_{i,h}, Amihud_{i,h-1}, AlgoCrowding_h, HLSpread_{i,h-1}, OrderSplitting_{i,h}, |OFI|_{i,h}, NewsIntensive_i, Post_h, DDD_{i,h}]'$$

where

$$|OFI|_{i,h} = \frac{1}{|T_{i,h}|} \sum_{t \in T_{i,h}} |OFI_{i,t}|$$

denotes the hourly mean absolute normalized order flow imbalance,

$$DDD_{i,h} = Post_h \times NewsIntensive_i \times Shock_{i,h}$$

is the triple-difference interaction indicator, and $PriceDisc_{i,h-1}$ is excluded from the regression feature set to avoid collinearity with quoted spread and illiquidity controls, and retained in the tail-classification specification below. To ensure rigorous out-of-sample generalization across unseen digital assets, we partition the $20$ assets into $K = 5$ disjoint asset folds from $G_1$ to $G_5$ and evaluate out-of-sample explanatory power by using:

$$R^2_{OOS} = 1 - \frac{\sum_{i,h} (y_{i,h} - \hat{y}_{i,h}^{(-k(i))})^2}{\sum_{i,h} (y_{i,h} - \bar{y})^2},$$

and

$$RMSE_{OOS} = \sqrt{\frac{1}{N}\sum_{i,h}(y_{i,h} - \hat{y}_{i,h}^{(-k(i))})^2},$$

where $\hat{y}_{i,h}^{(-k(i))}$ denotes the out-of-fold prediction for asset $i$ held out in fold $k(i)$, and $\bar{y}$ denotes the sample mean of $TailCrashRisk_{i,h}$.

We then apply Tree-based Shapley Additive Explanations (TreeSHAP) to decompose each prediction into an additive sum of exact marginal feature attributions:

$$f(x_{i,h}) = \phi_0 + \sum_{j=1}^{P} \phi_{j,i,h},$$

and

$$\phi_{j,i,h} = \sum_{s \subseteq F \setminus \{j\}} \frac{|S|!(P-|S|-1)!}{P!} [f_{S \cup \{j\}}(x_{i,h,S \cup \{j\}}) - f_S(x_{i,h,S})],$$

where

$$\phi_0 = E[f(x)]$$

denotes the baseline expected tail risk across the sample and $F$ is the full set of $P = 9$ predictors. From these local attributions, we compute each feature's global relative contribution ($I_j$):

$$I_j = 100 \times \frac{\sum_{i,h}|\phi_{j,i,h}|}{\sum_{k=1}^{P}\sum_{i,h}|\phi_{k,i,h}|}$$

and its directional monotonicity ($\rho_j$) via the Pearson correlation between feature realizations and their SHAP values,

$$\rho_j = Corr(x_{j,i,h}, \phi_{j,i,h}).$$

Furthermore, to uncover structural threshold inflections in algorithmic synchronization, we examine non-linear SHAP dependence profiles ($\phi_{j,i,h}$ plotted against $x_{j,i,h}$) conditioned on acute information-shock hours ($Shock_{i,h} = 1$) versus normal trading hours ($Shock_{i,h} = 0$).

To further verify whether synchronized AI trading and order-flow mechanisms contain incremental early-warning information for severe market dislocations, we formulate an out-of-sample binary classification task predicting extreme intraday flash crashes, defined as

$$C_{i,h} = I(TailCrashRisk_{i,h} \geq Q_{0.95}),$$

where $Q_{0.95}$ represents the sample-wide 95th percentile of $TailCrashRisk_{i,h}$ across asset-hours (5% positive class prevalence). Using 5-fold asset-grouped cross-validation with an XGBoost classifier ($M = 200$ trees, $d_{\max} = 3$, learning rate $\eta = 0.05$), we estimate out-of-sample crash probabilities:

$$p_{i,h} = Pr(C_{i,h} = 1 \mid w_{i,h})$$

under two nested specifications: a baseline liquidity and microstructure specification (Model 1),

$${w_{i,h}}^{Base} = [Shock_{i,h}, Post_h, NewsIntensive_i, HLSpread_{i,h-1}, Amihud_{i,h-1}, PriceDisc_{i,h-1}]^{'}$$

versus an AI-augmented specification (Model 2) incorporating cross-asset algorithmic crowding, algorithmic order-splitting intensity, absolute order-flow imbalance, and the triple-difference interaction indicator:

$${w_{i,h}}^{Aug} = [{w_{i,h}}^{Base}{'}, AlgoCrowding_h, OrderSplitting_{i,h}, |OFI|_{i,h}, DDD_{i,h}]^{'}.$$

Because extreme flash crashes represent rare tail regimes, we evaluate incremental predictive gains between Model 2 and Model 1,

$$\Delta AUC = AUC(\hat{p}^{Aug}) - AUC(\hat{p}^{Base}),$$

using both the area under the receiver operating characteristic curve ($ROC - AUC$) and the precision-recall curve ($PR - AUC$):

$$PR - AUC = \int\limits_0^1 Precision(r)dRecall(r),$$

where

$$p^{Base} = \{p_{i,h}^{Base}\}$$

and

$$p^{Aug} = \{p_{i,h}^{Aug}\}$$

denote the vectors of out-of-sample predicted flash-crash probabilities generated under $w_{i,h}^{Base}$ (Model 1) and $w_{i,h}^{Aug}$ (Model 2), respectively.

Finally, to formally quantify the proportion of LLM-induced flash-crash amplification transmitted via each algorithmic microstructure channel, we implement a non-parametric bootstrap structural mediation decomposition with $B = 1,000$ replications.

Before resampling, we demean each variable within asset $i$ ($\tilde{v}_{i,h} = v_{i,h} - \bar{v}_i$) to absorb asset fixed effects non-parametrically. In each bootstrap draw $b \in \{1, \cdots, 1000\}$ sampled with replacement from the demeaned panel, we estimate the total treatment effect $c^{(b)}$, the two first-stage channel responses $a_1^{(b)}$ (Channel 1: cross-asset algorithmic crowding) and $a_2^{(b)}$ (Channel 2: synchronized order-splitting intensity), and the joint second-stage partial sensitivities $(b_1^{(b)}, b_2^{(b)})$ via orthogonal least-squares projections:

$$TailCrashRisk_{i,h} = c^{(b)} DDD_{i,h} + u_{i,h}^{(b)},$$

$$AlgoCrowding_{h} = a_1^{(b)} DDD_{i,h} + e_{1,i,h}^{(b)},$$

$$OrderSplitting_{i,h} = a_2^{(b)} DDD_{i,h} + e_{2,i,h}^{(b)},$$

$$TailCrashRisk_{i,h} = c^{'(b)} DDD_{i,h} + b_1^{(b)} AlgoCrowding_{h} + b_2^{(b)} OrderSplitting_{i,h} + v_{i,h}^{(b)},$$

where $c'^{(b)}$ denotes the unmediated direct effect. The percentage mediation share transmitted through channel $k \in \{1, 2\}$ and the combined AI microstructure mediation share are computed in every replication as:

$$S_k^{(b)} = 100 \times \frac{a_k^{(b)} b_k^{(b)}}{c^{(b)}},$$

and

$$S_{Total}^{(b)} = 100 \times \frac{a_1^{(b)} b_1^{(b)} + a_2^{(b)} b_2^{(b)}}{c^{(b)}},$$

yielding empirical mean mediation shares

$$\bar{S}_k = \frac{1}{B} \sum_{b=1}^{B} S_k^{(b)},$$

$$\bar{S}_{Total} = \frac{1}{B} \sum_{b=1}^{B} S_{Total}^{(b)},$$

alongside non-parametric 95% confidence intervals $[S_k^{(0.025)}, S_k^{(0.975)}]$ derived from the 2.5th and 97.5th percentiles of the bootstrap distribution.

**Figure 3**
*Research Design and Empirical Framework for Research Question 2*

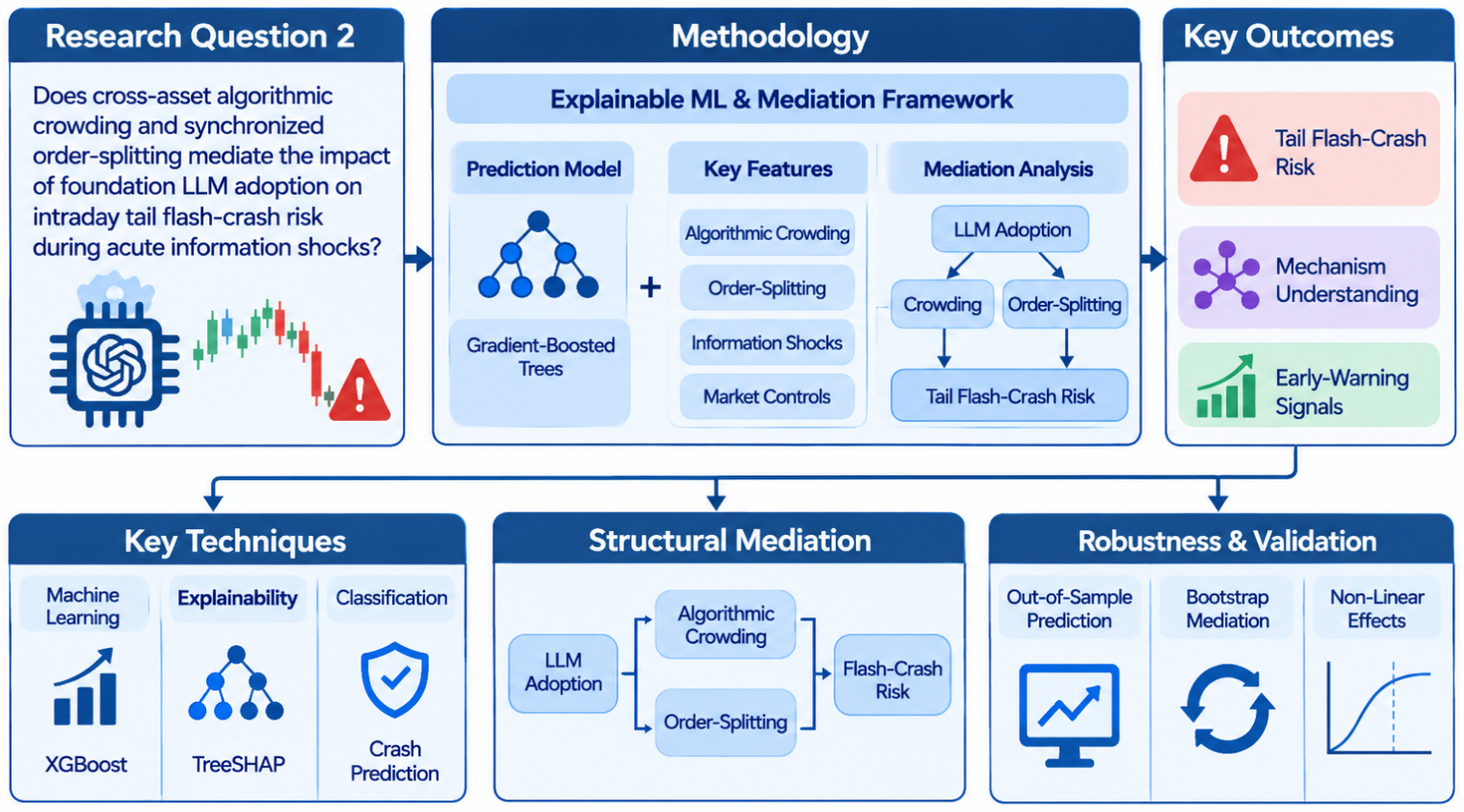

## (IV.5) Methodology of Cross-Asset Systemic Contagion and Network Structure Evolution

In the methodology for Research Question 3 (Figure 4), we examine whether LLM-driven algorithmic crowding increases cross-asset return synchronization and whether it propagates downside contagion from news-intensive hubs to the wider market. We construct a market-wide hourly systemic state panel across all $N = 20$ digital assets. Specifically, for every trading hour h containing at least 30 complete cross-sectional 1-minute return and order-flow observations $(T_h, |T_h| \geq 30)$, we aggregate five high-frequency systemic coupling and tail-spillover indicators capturing interactions between the News-Intensive leader group ($I_{News}, N_1 = 10$) and the News-Sparse follower group ($I_{Sparse}, N_2 = 10$):

$$CrossCorr_h = \frac{1}{N_1 N_2} \sum_{i \in I_{News}} \sum_{j \in I_{Sparse}} \rho_t(r_{i,t}, r_{j,t}),$$

$$AlgoCrowding_h = -\frac{1}{|T_h|} \sum_{t \in T_h} SD_i(OFI_{i,t}),$$

$$LeaderDrop_h = -\min_{t \in T_h} \left( \frac{1}{N_1} \sum_{i \in I_{News}} r_{i,t} \right),$$

$$SparseDrop_h = -\min_{t \in T_h} ( \frac{1}{N_2} \sum_{j \in I_{Sparse}} r_{j,t} ),$$

$$CoCrashBreadth_h = \frac{1}{N_2} \sum_{j \in I_{Sparse}} I( \min_{t \in T_h} r_{j,t} < -0.004 ),$$

where $CrossCorr_h$ measures average cross-group 1-minute return co-movement within hour $h$, $AlgoCrowding_h$ captures cross-asset order-flow synchronization, $LeaderDrop_h$ and $SparseDrop_h$ measure the worst 1-minute equal-weighted portfolio drawdown in each group, and $CoCrashBreadth_h$ quantifies the fraction of news-sparse assets experiencing simultaneous $1$-minute flash drops exceeding $0.4\%$.

To endogenously classify market hours into tranquil versus systemic contagion states without imposing arbitrary volatility cutoffs, we standardize the five-dimensional systemic state vector:

$$s_h = [CrossCorr_h, AlgoCrowding_h, LeaderDrop_h, SparseDrop_h, CoCrashBreadth_h]'$$

to zero mean and unit variance ($\tilde{s}_h$) and estimate a two-component Gaussian Mixture Model (GMM) with full covariance matrices:

$$p(\tilde{s}_h|\theta) = \sum_{k \in \{0,1\}} \pi_k N(\tilde{s}_h|\mu_k, \omega_k),$$

where $\pi_k$ denotes the mixing weight and $(\mu_k, \omega_k)$ represents the state-specific mean vector and full covariance matrix estimated via Expectation-Maximization (EM). Indexing $k = 1$ as the high-contagion crisis regime, we compute each hour’s posterior contagion probability:

$$\gamma_{h,1} = Pr(Z_h = 1|\tilde{s}_h) = \frac{\pi_1 N(\tilde{s}_h|\mu_1, \omega_1)}{\sum_{m \in \{0,1\}} \pi_m N(\tilde{s}_h|\mu_m, \omega_m)},$$

and define binary high-contagion regime occupancy as $I(\gamma_{h,1} > 0.5)$.

To detect extreme multi-asset tail dislocations that lie in sparse regions of the joint feature space, we complement the parametric mixture model with an unsupervised Isolation Forest anomaly detector ($M = 200$ isolation trees, contamination rate of $0.10$) trained on $\tilde{s}_h$. For each hour $h$, we define the systemic dislocation anomaly score as the negated decision function:

$$AnomalyScore_h = -d_{IF}(\tilde{s}_h) = -\left(2^{-\frac{E[L(\tilde{s}_h)]}{c(n)}} - \delta\right),$$

where $E[L(\tilde{s}_h)]$ is the average isolation path length across trees, $c(n)$ is the average path length of an unsuccessful search in a binary search tree of sample size $n$, and $\delta$ is the contamination-calibrated offset. Higher scores indicate more severe multi-asset systemic dislocations.

Finally, to evaluate structural changes in cross-asset return interconnectedness before and after the GPT-4 release ($h_0 =$ March 14, 2023, 17:00 UTC), we construct undirected weighted correlation networks

$$G_{Pre} = (V, E_{Pre}),$$

and

$$G_{Post} = (V, E_{Post}),$$

over the $N = 20$ asset nodes $V$. An edge $(i, j)$ is formed whenever the sub-period 1-minute return correlation $\rho_{ij}$ satisfies $\rho_{ij} \geq 0.62$, and structural network synchronization is measured via graph edge density:

$$D(G) = \frac{2|E|}{N(N-1)}.$$

Across all hourly regime, anomaly, and spillover metrics, we test for statistically significant structural shifts between the pre-GPT-4 ($Post_h = 0$) and post-GPT-4 ($Post_h = 1$) periods using two-sample $t$-tests with unequal variances.

**Figure 4**
*Research Design and Empirical Framework for Research Question 3*

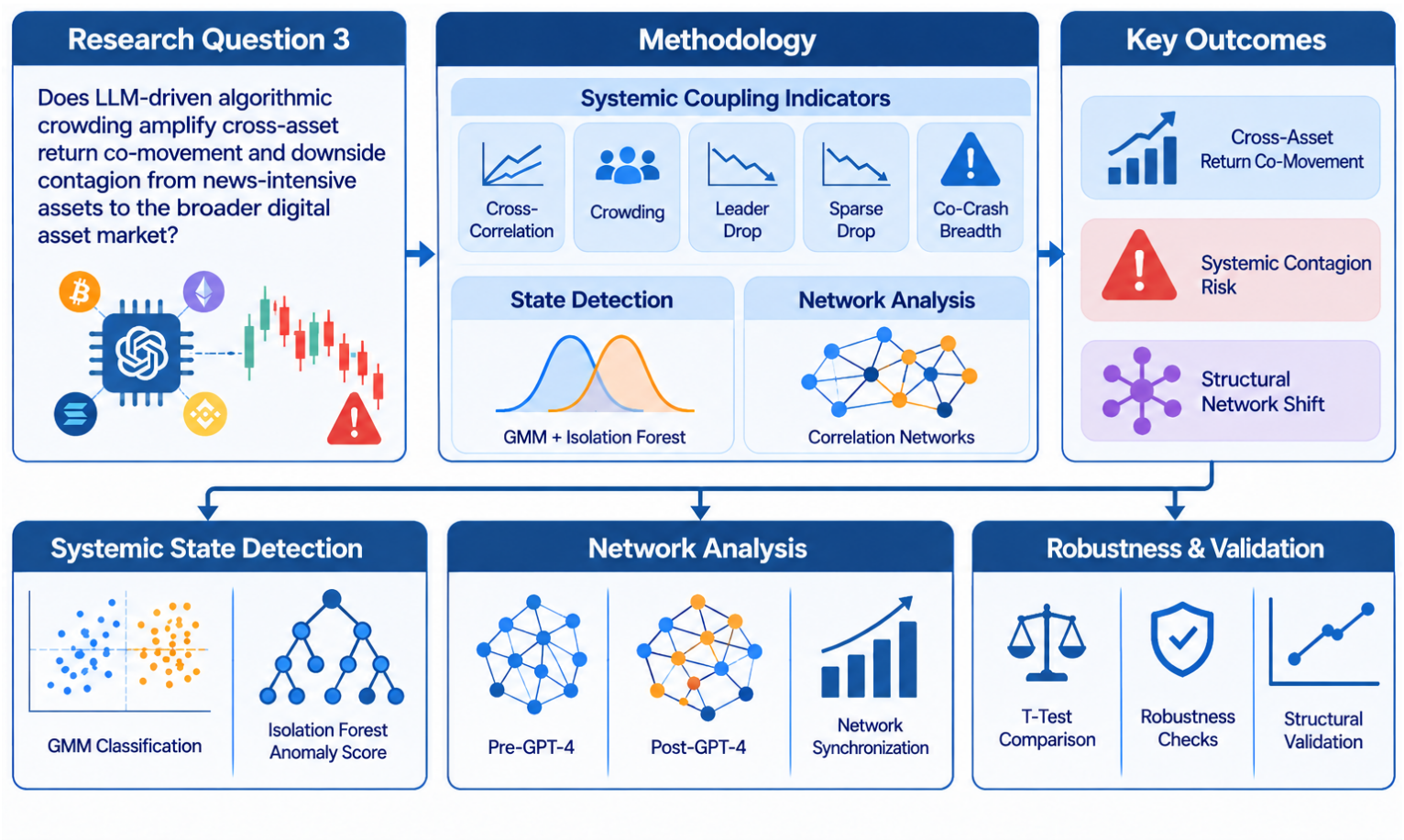

## (IV.6) Methodology of Identification Falsification, Robustness, and Economic Significance

In the methodology of Research Question 4 (Figure 5), to ensure that our baseline DDD estimates are capturing genuine algorithmic herding due to the adoption of GenAI rather than spurious herding driven by confounding macroeconomic shocks, mechanical volatility thresholds, or high-frequency microstructure noise, we run a full suite of identification falsification tests, dynamic event study analyses, sensitivity checks, and out-of-sample economic backtests.

First, to rule out confounding macro-financial turmoil, we examine the overlap between our 30-day sample window (28 Feb to 29 Mar 2023) and the acute banking crisis triggered by the SVB collapse and the temporary de-pegging of USDC. We re-estimate our baseline two-way fixed-effects DDD specification on a restricted subsample excluding the peak SVB crisis window from March 10, 2023 (00:00 UTC) through March 13, 2023 (23:59 UTC):

$$TailCrashRisk_{i,h} = \beta_1(Post_h \times NewsIntensive_i \times Shock_{i,h}) + \beta_2(Post_h \times NewsIntensive_i) + Z'_{i,h}\gamma + \mu_i + \lambda_h + \varepsilon_{i,h}$$

where $Z_{i,h}$ controls for cross-asset order-flow crowding interacted with news-intensive status ($AlgoCrowding_h \times NewsIntensive_i$) and high-frequency order splitting ($OrderSplitting_{i,h}$), $\mu_i$ and $\lambda_h$ absorb asset and hour fixed effects, and standard errors are clustered at the asset level. To further verify the parallel-trends assumption in an environment completely uncontaminated by either the SVB shock or the GPT-4 release, we conduct a saturated temporal placebo test restricted to the pre-SVB sample (February 28 to March 9, 2023), with a pseudo-treatment shock assigned on March 5, 2023 (17:00 UTC). In this specification, where $FakePost_h$ is an indicator equal to one for hours on or after March 5, 2023 (17:00 UTC) and zero otherwise, we saturate the regression with all lower-order pairwise interactions ($FakePost_h \times NewsIntensive_i$, $FakePost_h \times Shock_{i,h}$, and $NewsIntensive_i \times Shock_{i,h}$) alongside the pseudo-DDD term, verifying that the pseudo-treatment estimate is statistically indistinguishable from zero.

Second, to guard against finite-sample inference bias or spurious correlation due to cross-sectional clustering, we conduct a non-parametric Monte Carlo permutation test over $B = 300$ random draws. In each iteration $b \in \{1, \cdots, 300\}$, we randomly select 10 assets without replacement from the 20-cryptocurrency universe to form a placebo treatment group ($NewsIntensive_i^{(b)}$) and construct the placebo triple-interaction term:

$$X_{i,h}^{(b)} = Post_h \times NewsIntensive_i^{(b)} \times Shock_{i,h}.$$

Applying the Frisch–Waugh–Lovell (FWL) theorem, we two-way demean both the outcome variable $Y_{i,h}$ ($TailCrashRisk_{i,h}$) and the placebo regressor across asset and hour dimensions, after partialling out the control vector $Z_{i,h}$,

$$\tilde{Y}_{i,h} = Y_{i,h} - \bar{Y}_{i,\cdot} - \bar{Y}_{\cdot,h} + \bar{Y}_{\cdot,\cdot},$$

and

$$\tilde{X}_{i,h}^{(b)} = X_{i,h}^{(b)} - \bar{X}_{i,\cdot}^{(b)} - \bar{X}_{\cdot,h}^{(b)} + \bar{X}_{\cdot,\cdot}^{(b)},$$

to recover the empirical distribution of placebo slopes

$$\hat{\beta}^{(b)} = \frac{Cov(\ddot{X}_{i,h}^{(b)}, \ddot{Y}_{i,h})}{Var(\ddot{X}_{i,h}^{(b)})}$$

against our actual GPT-4 DDD estimate.

Third, we examine the temporal diffusion of tail fragility and test specification sensitivity across alternative econometric and microstructure specifications. Specifically, we estimate a dynamic event-study model by grouping hourly timestamps relative to the GPT-4 launch (March 14, 2023, 17:00 UTC) into consecutive 48-hour windows $k \in \{-7, -6, \cdots, +6\}$ and omitting the window immediately preceding the release ($k = -1$) as the benchmark:

$$TailCrashRisk_{i,h} = \sum_{k \neq -1} \beta_k I[Bin_h = k] \times NewsIntensive_i \times Shock_{i,h} + \theta DID_{i,h} + Z'_{i,h}\gamma + \mu_i + \lambda_h + \varepsilon_{i,h},$$

where $i$ and $h$ index digital assets and hourly intervals, respectively. $TailCrashRisk_{i,h}$ is the worst 1-minute downside return drop within hour $h$. $I[Bin_h = k]$ is an indicator equal to one if hour $h$ falls within event-time window $k$. $NewsIntensive_i$ is the indicator for news-intensive treated assets. $Shock_{i,h}$ is the acute information-arrival shock indicator (top 15% realized volatility). $DID_{i,h} = Post_h \times NewsIntensive_i$ is the baseline post-release treatment effect. $Z_{i,h}$ is the vector of microstructure control variables ($Crowding_h \times NewsIntensive_i$ and $AlgoSplitting_{i,h}$). $\mu_i$ and $\lambda_h$ are asset and hour fixed effects. $\varepsilon_{i,h}$ is the idiosyncratic error term clustered at the asset level.

To complement the lead–lag pattern we observed, we split the post-treatment period into an early LLM adoption phase (Days $+1$ to $+7$, March 14–21) and a full API diffusion phase (Days $+8$ to $+15$, March 22–29) to test whether algorithmic herding increases as developers begin to adopt the GPT-4 API into their automated execution pipelines.

We then check robustness across several dimensions by redefining $Shock_{i,h}$ at more stringent (top $10\%$) and wider (top $2$) realized volatility quantiles. We apply two-way standard error clustering across asset and hour (Asset $\times$ × Hour) and exclude the mega-cap market leaders (BTCUSDT and ETHUSDT). We also re-aggregate the 1-minute records into 5-minute execution bars to filter out the high-frequency bid–ask bounce, restrict our estimation to thin liquidity off-peak hours (22:00 to 12:00 UTC), and estimate a linear probability model (LPM) for the occurrence of extreme tail events

$$I[TailCrashRisk_{i,h} \geq Q_{0.95}(TailCrashRisk_i)]$$

and carry out an asymmetry falsification test by replacing the downside crash risk with the upside melt-up jump risk ($\max_{t \in T_{i,h}} (r_{i,t})$).

Finally, to quantify the economic magnitude of AI-induced liquidity evaporation for market makers, we construct a friction-adjusted, out-of-sample tail-risk hedging backtest over the post-GPT-4 period for news-intensive assets:

$$Post_h = 1,$$

and

$$NewsIntensive_i = 1.$$

Using an indicator for extreme hourly crashes

$$Y_{i,h}^{crash} = I[TailCrashRisk_{i,h} \geq Q_{0.95}(TailCrashRisk_i)],$$

we train a gradient-boosted decision tree classifier (XGBoost, $150$ trees, max depth of $3$, learning rate of $0.05$) on strictly lagged $(h - 1)$ microstructure signals (cross-asset algorithmic crowding, order splitting, absolute order flow imbalance, high–low spread, Amihud illiquidity, volatility) plus regime indicators. Out-of-sample crash probabilities $\hat{p}_{i,h}$ are generated via $5$-fold cross-validation ($k = 5$), grouped strictly by asset symbol to prevent any cross-sectional data leakage. In each hour h, a baseline unhedged liquidity provider captures $72\%$ of the high–low spread while suffering adverse-selection inventory losses during excess tail crashes and paying $1.9$ basis points per hour ($bps/h$) in transaction and funding friction:

$$\Pi_{i,h}^{raw} = 0.72 \times HLSpread_{i,h} - 1.15 \times \max(TailCrashRisk_{i,h} - Median(TailCrashRisk), 0) - 0.00019.$$

Under our AI-Crowding Risk-Off Strategy, whenever the out-of-sample crash probability $\hat{p}_{i,h}$ reaches or exceeds its 80th-percentile alert threshold ($\tau_p = 0.80$), the liquidity provider scales down inventory exposure from $w_{i,h} = 1.00$ to $w_{i,h} = 0.15$ ($\Pi_{i,h}^{hedged} = w_{i,h}\Pi_{i,h}^{raw}$). We evaluate equal-weighted hourly portfolio returns across Annualized Sharpe Ratio ($\sqrt{8760}$ scaling), Maximum Drawdown, Hourly 99% Value-at-Risk ($VaR_{99\%}$), and Hourly 99% Expected Shortfall ($ES_{99\%}$), and verify parameter stability across a two-dimensional sensitivity grid spanning alert thresholds

$$\tau_p \in \{0.70, 0.75, 0.80, 0.85, 0.90\}$$

and risk-off exposure weights

$$w \in \{0.00, 0.15, 0.30\}.$$

**Figure 5**
*Research Design and Empirical Framework for Research Question 4*

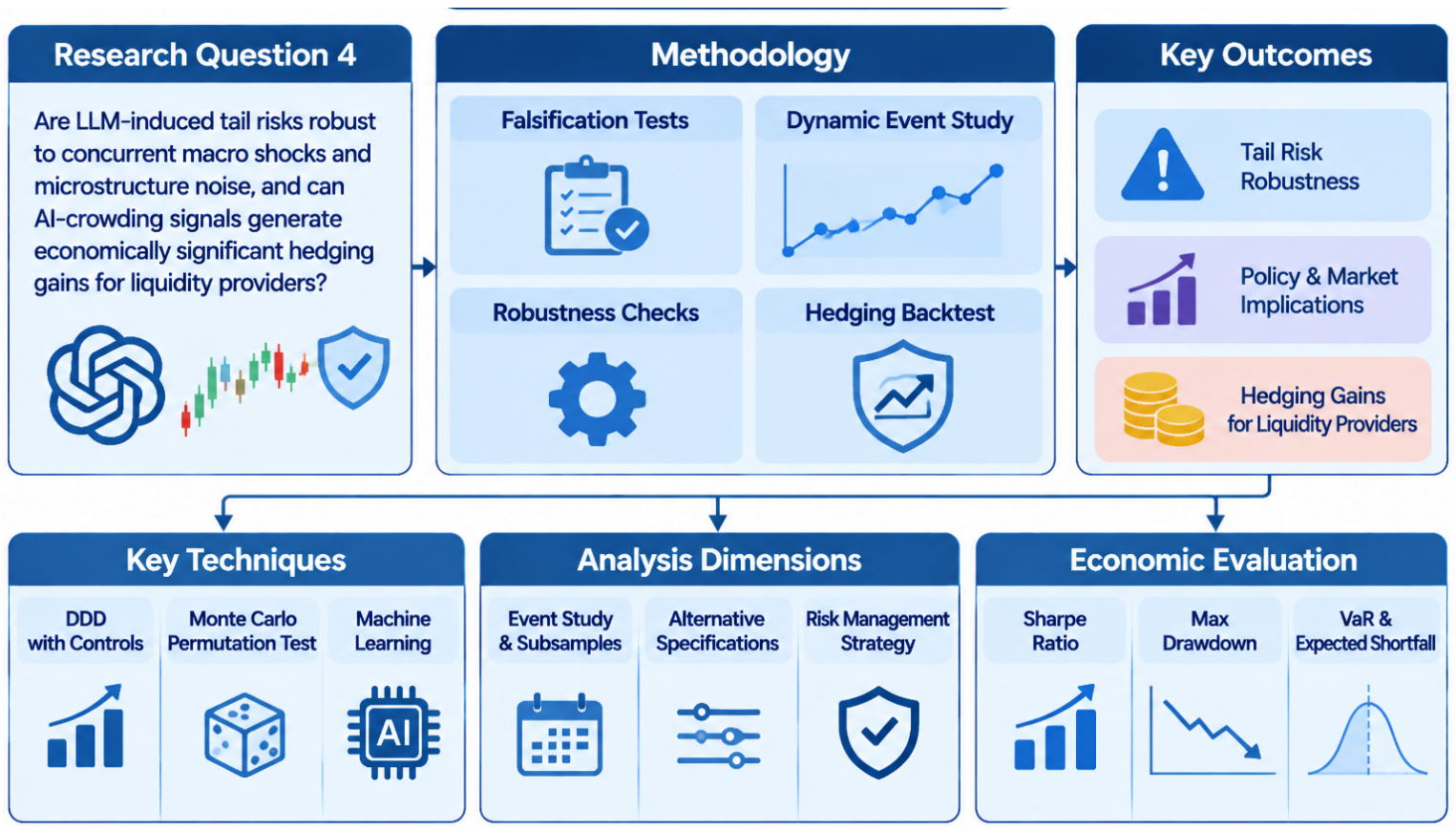

# V. Experimental Setup

## (V.1) Experimental Setup of High-Frequency Microstructure Shocks and Causal Identification

To empirically examine the microstructure effects of foundation LLM adoption in the continuous 24/7 digital asset markets, we build a high-frequency panel dataset from the Binance Vision spot market tick and candlestick archives. Our sample is a symmetric 30-day event window from February 28, 2023 to March 29, 2023, with the official public release of GPT-4 on March 14, 2023, at 17:00 UTC ($h_0$) at the center. Across $N = 20$ major cryptocurrencies, we retrieve $862,400$ raw 1-minute observations, which we then aggregate into a balanced asset-by-hour panel of $14,360$ observations $(i, h)$. To exploit cross-sectional variation in unstructured text sensitivity, we split the sample into a treatment group ($I_{News}$) of $10$ high media coverage Layer-1 and flagship digital assets (BTC, ETH, SOL, BNB, XRP, ADA, DOGE, AVAX, MATIC and LINK) and a control group ($I_{Sparse}$) of $10$ legacy and infrastructure digital assets (LTC, ATOM, UNI, ETC, XLM, FIL, TRX, ALGO, VET and ICP) which have very low daily news intensity.

Within each asset-hour $(i, h)$, we aggregate underlying 1-minute trading intervals $T_{i,h}$ ($|T_{i,h}| \leq 60$) to construct proxies across four microstructure dimensions. First, we capture market liquidity via the hourly mean of the high-low effective relative bid-ask spread proxy ($HLSpread_{i,h}$) and the Amihud illiquidity ratio ($Amihud_{i,h}$) per $\$1$ million of quote volume ($QuoteVol_{i,t}$). Second, we measure algorithmic execution and cross-asset herding via algorithmic order-splitting intensity ($OrderSplitting_{i,h}$, executed trade count per $\$10,000$ of quote volume) and hourly cross-asset algorithmic crowding ($AlgoCrowding_h$), defined as the negated cross-sectional standard deviation of minute-level order flow imbalance ($OFI_{i,t}$) averaged over valid minutes $T_h$ in hour $h$:

$$AlgoCrowding_h = -\frac{1}{|T_h|} \sum_{t \in T_h} SD_i(OFI_{i,t}),$$

and

$$OFI_{i,t} = \frac{2TakerBuyVol_{i,t} - TotalVol_{i,t}}{TotalVol_{i,t}}.$$

Third, we evaluate intraday price discovery efficiency via the negated absolute first-order return autocorrelation,

$$PriceDisc_{i,h} = -|Corr(r_{i,t}, r_{i,t-1})|,$$

computed over asset-hours with $|T_{i,h}| \geq 20$ valid 1-minute return observations and $Var(r_{i,t}) > 0$. Finally, we quantify systemic tail fragility via intraday tail flash-crash risk ($TailCrashRisk_{i,h}$), defined as the magnitude of the sharpest single-minute downward return excursion within hour $h$,

$$TailCrashRisk_{i,h} = -\min_{t \in T_{i,h}} (r_{i,t}),$$

alongside realized hourly volatility ($Volatility_{i,h}$), which defines the acute information-arrival shock regime

$$Shock_{i,h} = I(Volatility_{i,h} \geq Q_{0.85,i}).$$

All indices and core order-flow primitives used across our empirical pipeline are defined as follows:

- $i$: Subscript indexing an individual cryptocurrency asset ($i = 1, 2, \cdots, 20$).
- $t$ and $h$: Subscripts indexing 1-minute high-frequency intervals ($t$) within aggregated hourly trading windows ($h$).
- $TakerBuyVol_{i,t}$: Taker-buy base-asset volume for asset $i$ during minute $t$, representing buyer-initiated trades that actively cross the spread.
- $TotalVol_{i,t}$: Total executed base-asset volume for asset $i$ during minute $t$, where

$$TotalVol_{i,t} = TakerBuyVol_{i,t} + TakerSellVol_{i,t}.$$

- $OFI_{i,t}$: Net buyer-initiated order flow imbalance for asset $i$ during minute $t$, bounded within $[-1, 1]$ ($+1$ indicates $100\%$ buyer-initiated volume. $-1$ indicates $100\%$ seller-initiated volume).

- $SD_i(\cdot)$: Cross-sectional standard deviation operator computed across all $20$ assets $i$ within the same 1-minute timestamp $t$.
- $AlgoCrowding_h$: Hourly average of negated cross-sectional $OFI_{i,t}$ dispersion across valid minutes, where higher values (closer to $0$) indicate stronger cross-asset algorithmic synchronization and crowding.

## (V.2) Experimental Setup for Non-Linear Mechanism Attribution and Mediation Decomposition

To uncover the non-linear transmission channels through which AI-driven algorithmic trading triggers extreme flash crashes, we integrate explainable machine learning with non-parametric causal mediation analysis across our lagged asset-hour panel, with $N = 14,340$ observations after dropping the initial hour per asset. First, lagging all baseline liquidity and market state controls by one hour

$$Z_{i,h-1} = [HLSpread_{i,h-1}, Amihud_{i,h-1}, PriceDisc_{i,h-1}]'$$

to prevent mechanical simultaneity, we train an XGBRegressor ($M = 250$ trees, maximum depth $d = 4$, learning rate $\eta = 0.05$, and $0.80$ row/column subsampling) via $k$-fold asset-grouped cross-validation ($k = 5$) to predict hourly tail crash risk

$$y_{i,h} = TailCrashRisk_{i,h}.$$

We then apply TreeSHAP to decompose each model prediction $f(x_{i,h})$ into an additive sum of exact marginal feature attributions across the $P = 9$ predictors:

$$f(x_{i,h}) = \phi_0 + \sum_{j=1}^{P} \phi_{j,i,h}.$$

- $i$: Subscript indexing an individual cryptocurrency asset ($i = 1, 2, \cdots, 20$)
- $h$: Subscript indexing an aggregated hourly trading interval.
- $x_{i,h}$: The input predictor vector for asset $i$ during hour $h$, containing all $P = 9$ features.
- $f(\cdot)$: The trained gradient-boosted regression tree prediction function.
- $f(x_{i,h})$: The model's predicted intraday tail flash-crash risk for observation $(i, h)$.
- $\phi_0$: The baseline expected value, equal to the sample-wide average model prediction $E[f(x)]$, representing the unconditional prior level of tail crash risk before conditioning on any feature values.
- $P$: The total number of input features fed into the model, where $P = 9$.
- $j$: Summation index running over the $P$ input features ($j = 1, 2, \cdots, 9$).
- $\phi_{j,i,h}$: The exact SHAP (Shapley Additive exPlanations) attribution value of feature $j$ for observation $(i, h)$. It quantifies the marginal non-linear contribution of predictor $j$ in pushing the predicted tail crash risk for asset $i$ in hour $h$ upward ($\phi_{j,i,h} > 0$) or downward ($\phi_{j,i,h} < 0$) relative to the baseline expectation $\phi_0$.

In economic terms, the equation guarantees local accuracy that any predicted tail flash-crash risk $f(x_{i,h})$ can be decomposed without loss into the sample-wide baseline risk $\phi_0$ plus the exact algebraic sum of the marginal contributions $\phi_{j,i,h}$ from all nine microstructure and information-shock predictors.

## (V.3) Experimental Setup of Cross-Asset Systemic Contagion and Network Structure Evolution

To investigate whether algorithmic synchronization exacerbates cross-market systemic contagion, we elevate the analysis from asset-level panels to a market-wide hourly systemic state panel across all $N = 20$ digital assets. For each trading hour $h$ containing at least 30 complete cross-sectional 1-minute return and order-flow observations ($|T_h| \geq 30$), we construct a five-dimensional systemic state vector

$$s_h = [CrossCorr_h, AlgoCrowding_h, LeaderDrop_h, SparseDrop_h, CoCrashBreadth_h]',$$

capturing average cross-group return co-movement between the News-Intensive leader group ($I_{News}$, $N_1 = 10$) and the News-Sparse follower group ($I_{Sparse}$, $N_2 = 10$), market-wide algorithmic crowding, maximum 1-minute equal-weighted portfolio drawdowns for leaders and followers, and multi-asset co-crash breadth (the fraction of news-sparse assets experiencing a 1-minute return drop exceeding 0.4%). Using standardized state features ($\tilde{s}_h$), we fit a two-component GMM with full covariance matrices ($\mu_k$, $\Sigma_k$) and mixing weights $\pi_k$ ($k \in \{0, 1\}$) to compute each hour's posterior probability of occupying the high-contagion crisis regime ($k = 1$) and binary regime occupancy $I(\gamma_{h,1} > 0.5)$.

Alongside the GMM, we train an unsupervised Isolation Forest ($M = 200$ trees, contamination rate of $0.10$) on $\tilde{s}_h$ to obtain hourly systemic dislocation anomaly scores

$$AnomalyScore_h = -d_{IF}(\tilde{s}_h).$$

We further construct pre- and post-GPT-4 undirected correlation networks

$$G_{Pre} = (V, E_{Pre}),$$

$$G_{Post} = (V, E_{Post}),$$

over the $N = 20$ asset nodes $V$, forming an edge $(i, j) \in E$ whenever sub-period 1-minute return correlation satisfies $\rho_{ij} \geq 0.62$, and evaluate structural coupling via graph edge density:

$$D(G) = \frac{2|E|}{N(N-1)}.$$

- $G$: Denotes the constructed undirected cross-asset return correlation network, where each node represents a cryptocurrency and each edge represents strong return co-movement between a pair of assets.
- $D(G)$: The graph edge density of network $G$, measuring the overall interconnectedness and synchronization of the cryptocurrency market. It is bounded within $[0, 1]$, where $0$ indicates no strong correlation links exist between any assets, while $1$ indicates a complete graph where every pair of assets is strongly linked.
- $N$: The total number of nodes (vertices) in the network, representing the total number of cryptocurrency assets in the sample.
- $|E|$: The cardinality of the edge set $E$, representing the actual number of undirected edges in graph $G$. The count of unique asset pairs $(i, j)$ whose sub-period 1-minute return correlation satisfies $\rho_{ij} \geq 0.62$.

- $\frac{N(N-1)}{2}$ (captured by dividing $|E|$ by $\frac{N(N-1)}{2}$, hence the factor of $2$ in the numerator): The maximum theoretically possible number of undirected edges in a simple graph with $N$ nodes, equal to the binomial coefficient $\binom{N}{2}$. With $N = 20$ assets, the maximum possible number of pairwise links is $\frac{20 \times 19}{2} = 190$.

Across all hourly regime, anomaly, and spillover metrics, we test for pre- versus post-GPT-4 structural shifts using Welch's two-sample $t$-tests with unequal variances. Finally, we validate causal identification and economic significance through SVB macro-crisis exclusion tests (March 10–13, 2023), clean pre-SVB temporal placebos, $300$-run two-way demeaned permutation tests, multi-frequency ($5$-minute and $15$-minute) aggregations, and a friction-adjusted out-of-sample market-making tail-hedging backtest.

## (V.4) Experimental Setup of Identification Falsification, Robustness, and Economic Significance

To validate our causal identification against confounding macro-financial shocks and to confirm the practical relevance of our findings, we run a full suite of falsification, sensitivity, and economic backtesting analyses. First of all, to rule out any contamination from the March 2023 SVB banking crisis, we re-estimate our baseline DDD specification post-exclusion of the SVB crisis peak (March 10–13, 2023)and then run a saturated temporal placebo test on the clean pre-SVB sample (February 28 - March 9, 2023) using a pseudo-shock timestamp of March 5 at 17:00 UTC, a $300$ two-way demeaned Monte Carlo permutation test to assign treatment status across assets randomly.

Second, we examine econometric and microstructure sensitivity by varying information-shock thresholds (top $10\%$ and top $20\%$ realized volatility quantiles), applying two-way standard error clustering (Asset $\times$ Hour), removing mega-cap leaders (BTC and ETH), aggregating 1-minute records into 5-minute bars to filter bid--ask bounce, partitioning early adoption (Days $+1$ to $+7$) versus full API diffusion (Days $+8$ to $+15$) phases, estimating a dynamic 48-hour binned event-study trajectory around the GPT-4 release, and testing for asymmetric liquidity evaporation by contrasting downside tail crashes against upside melt-up jumps alongside extreme tail linear probability models

$$I[TailCrashRisk_{i,h} \geq Q_{0.95}(TailCrashRisk_i)]$$

and thin-liquidity off-peak sessions (22:00 - 12:00 UTC). Finally, to quantify economic significance in the post-GPT-4 regime ($Post_h = 1$, $NewsIntensive_i = 1$), we construct a friction-adjusted out-of-sample market-making backtest on news-intensive assets, capturing $0.72 \times HLSpread_{i,h}$ minus adverse-selection tail losses and $1.9\ bps/hr$ transaction costs, utilizing 5-fold asset-grouped XGBoost flash-crash probabilities ($p_{i,h}$) trained on 1-hour lagged ($h - 1$) microstructure features to dynamically scale down liquidity exposure from $100\%$ to $15\%$ ($w = 0.15$) when predicted crash risk breaches the 80th percentile ($\tau_p = 0.80$):

$$\Pi_{i,h}^{hedged} = \left[1 - (1 - w)I\left(p_{i,h} \geq Q_{\tau_p}(p)\right)\right]\Pi_{i,h}^{raw}$$

- $i$: Subscript indexing an individual cryptocurrency asset (specifically, one of the $10$ news-intensive digital assets in the post-GPT-4 out-of-sample backtest).
- $h$: Subscript indexing an hourly trading interval during the post-GPT-4 evaluation window.

- $\Pi_{i,h}^{raw}$: The unhedged hourly net return of a baseline liquidity provider for asset $i$ in hour $h$, equal to $0.72 \times HLSpread_{i,h}$ minus adverse-selection tail losses and $1.9\ bps/hr$ in execution and funding frictions.
- $\Pi_{i,h}^{hedged}$: The dynamically hedged hourly net return for asset $i$ in hour $h$ under the AI-Crowding Risk-Off Strategy.
- $p_{i,h}$: The out-of-sample predicted probability of an extreme intraday flash crash for asset $i$ in hour $h$ (bounded within $[0, 1]$), generated by the 5-fold ($k = 5$) asset-grouped XGBoost classifier trained on strictly lagged ($h - 1$) microstructure signals.
- $\tau_p$: The alert quantile threshold, set to $\tau_p = 0.80$ (the 80th percentile) in the baseline strategy and varied across $\tau_p \in \{0.70, 0.75, 0.80, 0.85, 0.90\}$ in the parameter sensitivity grid.
- $Q_{\tau_p}(p)$: The $\tau_p$-th sample quantile cutoff of the out-of-sample predicted crash probability distribution $p$ (e.g., the 80th-percentile threshold when $\tau_p = 0.80$).
- $I(\cdot)$: The indicator function, which equals $1$ when the condition $p_{i,h} \geq Q_{\tau_p}(p)$ holds (predicted crash probability breaches or equals the alert threshold), and $0$ otherwise.
- $w$: The risk-off inventory exposure weight, set to $w = 0.15$ (retaining $15\%$ market-making exposure) in the baseline strategy and tested across $w \in \{0.00, 0.15, 0.30\}$ in the sensitivity grid.

We evaluate equal-weighted hourly portfolio returns across annualized Sharpe ratios ($\sqrt{8,760}$ scaling), maximum drawdown, hourly $99\%$ Value-at-Risk ($VaR_{99\%}$), and hourly $99\%$ Expected Shortfall ($ES_{99\%}$) across this two-dimensional grid of alert thresholds (70th - 90th percentiles) and risk-off exposure weights ($0\%$, $15\%$, and $30\%$).

# VI. Result

## (VI.1) Result of High-Frequency Microstructure Shocks and Causal Identification

To examine the baseline unconditional effects of the GPT-4 release across our sample of $20$ major digital assets over the $30$-day event window (comprising $862,400$ one-minute high-frequency observations aggregated into $14,360$ asset-hour panel observations), we estimate two-way fixed-effects DID regressions controlling for asset and hourly time fixed effects, with standard errors clustered at the asset level. We regress market liquidity and price discovery efficiency on the baseline interaction term ($DID = Post \times NewsIntensive$), alongside realized hourly volatility and algorithmic order-splitting intensity, to isolate the incremental information-processing effect of foundation LLMs from baseline inventory risk, adverse selection costs, and conventional high-frequency order slicing (Table 1) & (Table 2). We replace realized hourly volatility with the interaction between cross-asset algorithmic crowding and news intensity (Table 3) to avoid mechanical collinearity with the extreme-return tail crash measure while directly testing whether synchronized order-flow herding drives localized flash crashes. Drawing on classic market microstructure theory (Kyle, 1985; Glosten & Milgrom, 1985; O'hara, 1997), we evaluate how a new trading technology reshapes market quality by examining three complementary pillars: liquidity, price discovery efficiency, and market stability. Accordingly, we specify three core dependent variables across our panel regressions: the effective bid-ask spread proxy ($HLSpread_{i,h}$) to capture intraday market liquidity and trading friction, negative absolute first-order return autocorrelation $-|AR(1)|_{i,h}$ ($PriceDisc_{i,h}$) to measure intraday price discovery efficiency, and intraday tail flash-crash risk ($TailCrashRisk_{i,h}$) to evaluate systemic fragility during extreme price dislocations.

By investigating intraday market liquidity (Table 1), we examine the two-way fixed-effects DID specification

$$HLSpread_{i,h} = \beta_1 DID_{i,h} + \beta_2 OrderSplitting_{i,h} + \beta_3 Volatility_{i,h} + \mu_i + \lambda_h + \varepsilon_{i,h}$$

where $HLSpread_{i,h}$ is the effective bid-ask spread proxy for asset $i$ in hour $h$, and $(Post_h \times NewsIntensive_i)$ captures the baseline treatment interaction. $OrderSplitting_{i,h}$ denotes algorithmic order-splitting intensity. $Volatility_{i,h}$ represents realized hourly volatility. $\mu_i$ and $\lambda_h$ denote asset and hourly time fixed effects, respectively, which absorb the standalone $Post_h$ and $NewsIntensive_i$ terms. Finally, $\varepsilon_{i,h}$ is the error term clustered at the asset level.

By investigating intraday price discovery efficiency (Table 2), we evaluate intraday price discovery efficiency and retain the same explanatory variable structure and estimates

$$PriceDisc_{i,h} = \beta_1 DID_{i,h} + \beta_2 OrderSplitting_{i,h} + \beta_3 Volatility_{i,h} + \mu_i + \lambda_h + \varepsilon_{i,h}$$

where $PriceDisc_{i,h}$ $(-|AR(1)|_{i,h})$ measures the negative absolute first-order return autocorrelation alongside the DID interaction $(Post_h \times NewsIntensive_i)$, algorithmic order-splitting intensity $(OrderSplitting_{i,h})$, realized hourly volatility $(Volatility_{i,h})$, and two-way fixed effects ($\mu_i$ and $\lambda_h$).

By investigating systemic fragility and localized flash crashes (Table 3), we replace realized hourly volatility with the interaction between cross-asset algorithmic crowding and news intensity $(AlgoCrowding_h \times NewsIntensive_i)$ to prevent mechanical collinearity with extreme return tail events, estimating

$$TailCrashRisk_{i,h} = \beta_1 DID_{i,h} + \beta_2 (AlgoCrowding_h \times NewsIntensive_i) + \beta_3 OrderSplitting_{i,h} + \mu_i + \lambda_h + \varepsilon_{i,h}$$

where $TailCrashRisk_{i,h}$ denotes intraday tail flash-crash risk.

Across all three baseline specifications, the unconditional interaction term $DID_{i,h}$ yields economically small effects that are statistically indistinguishable from zero: $\beta_1 = 6.655 \times 10^{-7}$ ($t = 0.0325, p = 0.9741$) (Table 1) for the effective bid-ask spread proxy, $\beta_1 = 9.3798 \times 10^{-4}$ ($t = 0.1561, p = 0.8759$) (Table 2) for intraday price discovery efficiency $-|\text{AR}(1)|$, and $\beta_1 = 9.0428 \times 10^{-5}$ ($t = 0.5371, p = 0.5912$) (Table 3) for intraday tail flash-crash risk. These unconditional averages indicate that deploying foundation LLMs does not uniformly alter market microstructure during routine, low-information trading hours, motivating our subsequent DDD analysis conditioned on acute information-arrival shocks. Taken together, the negligible point estimates and high $p$-values show that the average baseline DID treatment effect is both economically trivial and not statistically significant across all three microstructure dimensions (Tables 1–3). Turning to the control variables, although the unconditional average treatment effect is negligible, the baseline regressions highlight the critical role of algorithmic execution intensity and return volatility in shaping intraday market quality. Specifically, algorithmic order-splitting intensity is significantly and negatively associated with both effective bid-ask spreads ($\beta_2 = -1.0021 \times 10^{-6}$, $t = -5.1585$, $p < 0.0001$) (Table 1) and intraday tail crash risk ($\beta_3 = -3.5466 \times 10^{-6}$, $t = -2.1721$, $p = 0.0299$) (Table 3), suggesting that granular order slicing by automated liquidity providers helps compress quoted spreads and dampen extreme downward price jumps during normal market conditions. Meanwhile, realized hourly volatility strongly widens effective spreads ($\beta_3 = 1.1219$, $t = 35.7964$, $p < 0.0001$) (Table 1) and significantly degrades intraday price discovery efficiency ($\beta_3 = -11.5904$, $t = -2.3886$, $p = 0.0169$) (Table 2), showing that heightened price turbulence impedes immediate incorporation of information.

**Table 1**
*Market Liquidity (Dependent Variable: Effective Spread Proxy)*

| | Parameter | Standard Error | $t$-Statistic | $p$-Value | Lower CI | Upper CI |
|---|---|---|---|---|---|---|
| DID (Post × News-Intensive) | $6.6546 \times 10^{-7}$ | $2.0496 \times 10^{-5}$ | 0.0325 | 0.9741 | $-3.9510 \times 10^{-5}$ | $4.0841 \times 10^{-5}$ |
| Algorithmic Order-Splitting Intensity | $-1.0021 \times 10^{-6}$ | $1.9426 \times 10^{-7}$ | $-5.1585$ | $< 0.0001$ | $-1.3830 \times 10^{-6}$ | $-6.2133 \times 10^{-7}$ |
| Realized Hourly Volatility | 1.1219 | 0.0313 | 35.7964 | $< 0.0001$ | 1.0604 | 1.1833 |

*Note.* CI denotes Confidence Interval.

**Table 2**
*Price Discovery Efficiency (Dependent Variable:* $-|AR(1)|$*)*

| | Parameter | Standard Error | $t$-Statistic | $p$-Value | Lower CI | Upper CI |
|---|---|---|---|---|---|---|
| DID (Post × News-Intensive) | $9.3798 \times 10^{-4}$ | 0.0060 | 0.1561 | 0.8759 | $-0.0108$ | 0.0127 |
| Algorithmic Order-Splitting Intensity | $-3.6442 \times 10^{-4}$ | $2.4096 \times 10^{-4}$ | $-1.5124$ | 0.1305 | $-8.3675 \times 10^{-4}$ | $1.0790 \times 10^{-4}$ |
| Realized Hourly Volatility | $-11.5904$ | 4.8524 | $-2.3886$ | 0.0169 | $-21.1017$ | $-2.0791$ |

*Note.* CI denotes Confidence Interval.

**Table 3**
*Systemic Fragility (Dependent Variable: Intraday Tail Crash Risk)*

| | Parameter | Standard Error | $t$-Statistic | $p$-Value | Lower CI | Upper CI |
|---|---|---|---|---|---|---|
| DID (Post × News-Intensive) | $9.0428 \times 10^{-5}$ | $1.6837 \times 10^{-4}$ | 0.5371 | 0.5912 | $-2.3961 \times 10^{-4}$ | $4.2046 \times 10^{-4}$ |
| Cross-Asset Crowding × News-Intensive | $-0.0012$ | 0.0015 | $-0.7581$ | 0.4484 | $-0.0041$ | 0.0018 |
| Algorithmic Order-Splitting Intensity | $-3.5466 \times 10^{-6}$ | $1.6328 \times 10^{-6}$ | $-2.1721$ | 0.0299 | $-6.7472 \times 10^{-6}$ | $-3.4604 \times 10^{-7}$ |

*Note.* CI denotes Confidence Interval.

The GenAI shock (GPT-4) and the high-frequency crypto market microstructure (Figure 6) provide a visual confirmation of these baseline econometric results across the four panels. Panel A shows the daily evolution of the effective bid-ask spread (in $bps$) for the news-intensive treatment group and the news-sparse control group around the GPT-4 launch on March 14th. The two series are virtually identical throughout the pre-shock and post-shock periods, peaking at around $18 - 20\ bps$ circa the mid-March volatility episode and then returning to the $8 - 12\ bps$ range. The pre-trend is clearly parallel, and the visual shows no sustained divergence in unconditional liquidity post-shock. Panel B shows dynamic difference-in-differences event-study estimates for intraday price discovery efficiency ($-|AR(1)|$) over a $[-10, +10]$-day window relative to the GPT-4 release ($d = -1$ is the baseline, where $d$ is the day index relative to the release date), with $95\%$ asset-clustered confidence intervals. The pre-treatment lead coefficients are all very close to zero, and their confidence intervals cross zero, consistent with the parallel trends assumption. The post-treatment daily estimates are statistically indistinguishable from zero over the entire horizon, so there is no evidence of a uniform shift in unconditional return predictability from the foundation LLM deployment. Panel C examines the post-GPT-4 cross-sectional mechanism via a $25$-quantile binned scatterplot of cross-asset algorithmic crowding against intraday tail flash crash risk (worst $1$-minute return drop). A very clear positive relationship emerges between algorithmic crowding and intraday tail crash risk across the market as a whole. Still, the fitted slopes and confidence bands for the news-intensive and news-sparse groups are virtually identical throughout. Panel D summarizes the standardized DID treatment effects in standard deviation units, along with their $95\%$ clustered confidence intervals: the point estimates are all trivial across the three dimensions, up $0.010SD$ in effective spread, up $0.001SD$ in price discovery efficiency, and up $0.045SD$ in intraday tail crash risk, with all confidence intervals crossing zero.

**Figure 6**

*AI Shock & High-Frequency Crypto Market Microstructure*

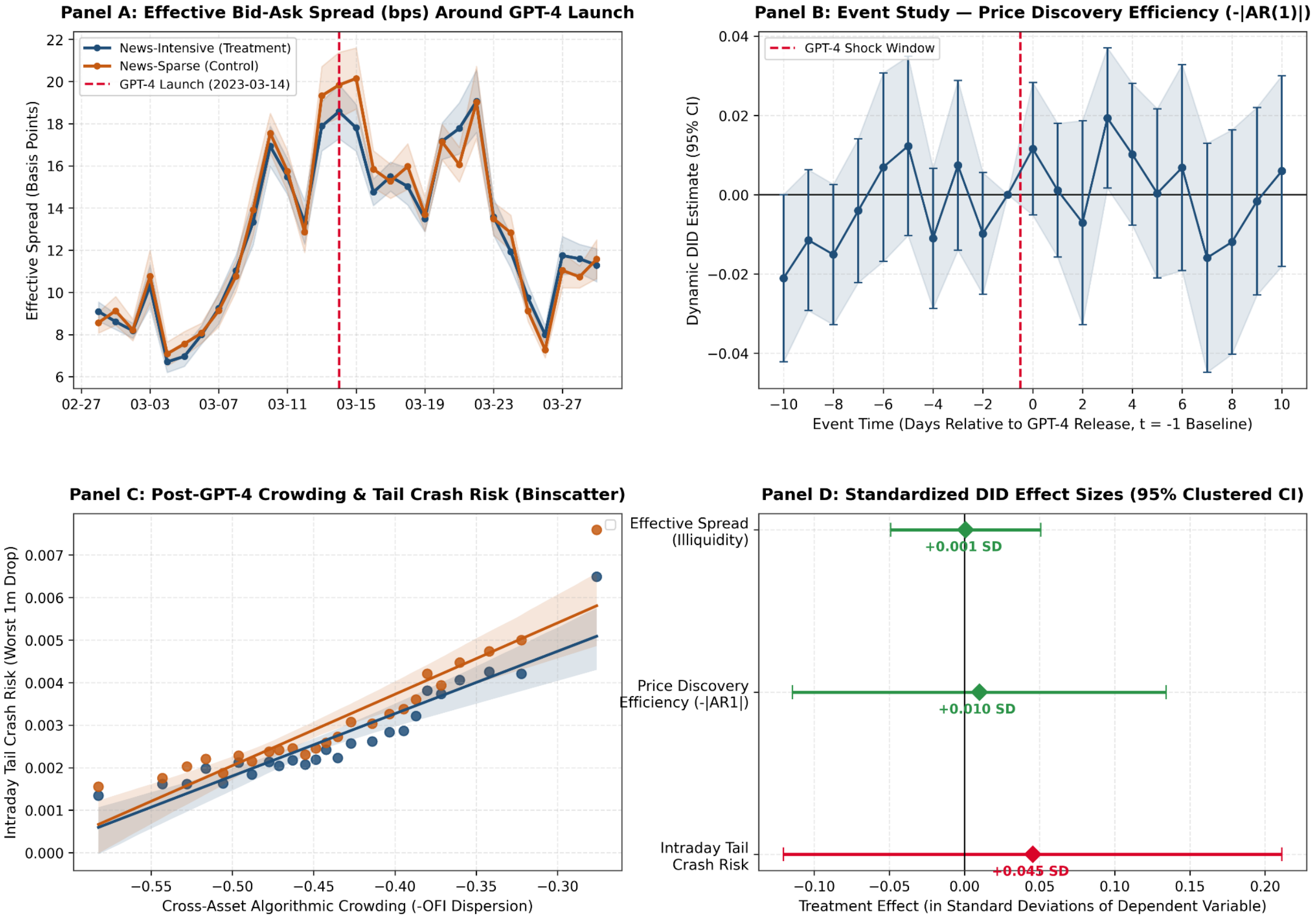

To contextualize these baseline estimates and examine unconditional shifts in market structure around the GPT-4 release, we report full-sample summary statistics alongside univariate pre- versus post-GPT-4 mean comparisons across our $14,360$ asset-hour observations (Table 4). In unconditional univariate tests, the post-GPT-4 period shows a pronounced surge in cross-asset algorithmic crowding ($Diff = 0.0538$, $t = 40.9772$), along with higher intraday price discovery efficiency ($Diff = 0.0073$, $t = 4.5963$) and lower Amihud illiquidity ($Diff = -0.1539$, $t = -10.9743$). At the same time, both effective bid-ask spreads ($Diff = 2.5799 \times 10^{-4}$, $t = 19.4998$) and intraday tail flash-crash risk ($Diff = 4.3952 \times 10^{-4}$, $t = 13.3125$) rise significantly in raw univariate comparisons. Because unconditional averages conflate LLM deployment with market-wide macroeconomic shocks during the event window, isolating the true mechanism of AI-driven trading requires conditioning on acute information arrival.

**Table 4**
*Descriptive Statistics & Univariate Pre/Post GPT-4 Comparison*

| Variable | Mean | Standard Error | Median | Pre-GPT4 Mean | Post-GPT4 Mean | Difference (Post−Pre) | $t$-Statistic |
| --- | --- | --- | --- | --- | --- | --- | --- |
| Effective Bid-Ask Spread Proxy | 0.0013 | $8.0333 \times 10^{-4}$ | 0.0011 | 0.0012 | 0.0014 | $2.5799 \times 10^{-4}$ | 19.4998 |
| Amihud Illiquidity Ratio | 0.2978 | 0.8361 | 0.0491 | 0.3761 | 0.2222 | $-0.1539$ | $-10.9743$ |
| Intraday Price Discovery Efficiency | $-0.1250$ | 0.0947 | $-0.1059$ | $-0.1287$ | $-0.1215$ | 0.0073 | 4.5963 |
| Intraday Tail Flash-Crash Risk | 0.0027 | 0.0020 | 0.0022 | 0.0025 | 0.0029 | $4.3952 \times 10^{-4}$ | 13.3125 |
| Algorithmic Order-Splitting Intensity | 53.2220 | 37.0232 | 43.0393 | 56.8471 | 49.7161 | $-7.1310$ | $-11.5615$ |
| Absolute Order Flow Imbalance | 0.4190 | 0.1523 | 0.4141 | 0.4453 | 0.3935 | $-0.0517$ | $-20.6053$ |
| Cross-Asset Algorithmic Crowding | $-0.4641$ | 0.0829 | $-0.4704$ | $-0.4914$ | $-0.4376$ | 0.0538 | 40.9772 |
| Realized Hourly Volatility | 0.0010 | $5.8432 \times 10^{-4}$ | $8.9355 \times 10^{-4}$ | $9.4158 \times 10^{-4}$ | 0.0011 | $1.5836 \times 10^{-4}$ | 16.3796 |

*Note.* Table 4 reports descriptive statistics and univariate Welch's $t$-tests comparing pre-GPT-4 and post-GPT-4 regimes across 20 digital assets ($N = 14,360$ asset–hour observations). All variables are statistically significant with $p < 0.0001$.

To test whether LLM-enabled algorithms materially alter market microstructure in the face of unstructured news actually arriving, we estimate two-way fixed effects DDD regressions which share the same key explanatory variable ($X$), the triple interaction term DDD, where Information-Arrival Shock ($Shock_{i,h}$) $= 1$ during the hours when the asset is in the top 15% of its own asset-specific volatility. We examine three different dependent variables ($Y$) that capture different aspects of market quality: market liquidity (Table 5), informational efficiency (Table 6), and systemic fragility (Table 7).

By evaluating intraday market liquidity during acute news shocks (Table 5), we estimate the two-way fixed-effects triple-differences (DDD) regression

$$HLSpread_{i,h} = \beta_1 DDD_{i,h} + \beta_2 DID_{i,h} + \beta_3 (Post_h \times Shock_{i,h}) + \beta_4 (NewsIntensive_i \times Shock_{i,h}) + \beta_5 OrderSplitting_{i,h} + \mu_i + \lambda_h + \varepsilon_{i,h}$$

where $HLSpread_{i,h}$ is the effective bid-ask spread proxy,

$$DDD_{i,h} \equiv DID_{i,h} \times Shock_{i,h}$$

denotes the triple-interaction term with $Shock_{i,h}$ equal to one during hours in the top 15% of asset-specific volatility,

$$DID_{i,h} \equiv Post_h \times NewsIntensive_i$$

is the baseline DID interaction, $OrderSplitting_{i,h}$ measures algorithmic order-splitting intensity, $\mu_i$ and $\lambda_h$ represent asset and hourly time fixed effects, and $\varepsilon_{i,h}$ is the asset-clustered error term.

By testing intraday price discovery efficiency under information shocks (Table 6), we retain the exact same explanatory variables and estimate

$$PriceDisc_{i,h} = \beta_1 DDD_{i,h} + \beta_2 DID_{i,h} + \beta_3 (Post_h \times Shock_{i,h}) + \beta_4 (NewsIntensive_i \times Shock_{i,h}) + \beta_5 OrderSplitting_{i,h} + \mu_i + \lambda_h + \varepsilon_{i,h}$$

where $PriceDisc_{i,h}$ captures negative absolute first-order return autocorrelation alongside the triple-interaction term ($DDD_{i,h}$), lower-order two-way interactions ($DID_{i,h}$, $Post_h \times Shock_{i,h}$, and $NewsIntensive_i \times Shock_{i,h}$), algorithmic order-splitting intensity ($OrderSplitting_{i,h}$), and two-way fixed effects ($\mu_i$ and $\lambda_h$).

By investigating systemic fragility and localized flash-crash risk (Table 7), we replace the two shock-related lower-order interactions with the interaction between cross-asset algorithmic crowding and news intensity ($AlgoCrowding_h \times NewsIntensive_i$) to directly test synchronized order-flow herding without mechanical volatility collinearity, estimating

$$TailCrashRisk_{i,h} = \beta_1 DDD_{i,h} + \beta_2 DID_{i,h} + \beta_3 (AlgoCrowding_h \times NewsIntensive_i) + \beta_4 OrderSplitting_{i,h} + \mu_i + \lambda_h + \varepsilon_{i,h}$$

where $TailCrashRisk_{i,h}$ denotes intraday tail flash-crash risk.

The triple-interaction DDD coefficient on the effective bid-ask spread proxy is negative and statistically significant ($\beta_1 = -2.8391 \times 10^{-4}$, $t = -2.6296$, $p = 0.0086$), corresponding to a $23.4\%$ reduction relative to the unconditional sample mean ($0.00128$) and demonstrating that following the GPT-4 launch, news-intensive assets experience substantially narrower spreads during information shocks, consistent with faster AI-assisted quote updating and liquidity provision (Table 5). For intraday price discovery efficiency, the DDD coefficient is positive ($\beta_1 = 0.0113$, $t = 1.5074$, $p = 0.1317$) (Table 6), representing a $9.0\%$ improvement relative to the unconditional sample mean ($-0.12503$) (Table 4). Although statistically insignificant at conventional levels, the positive point estimate is directionally consistent with faster incorporation of breaking news into asset prices, with no evidence of informational degradation. DDD enters positively and significantly for intraday tail flash-crash risk ($\beta_1 = 0.0013$, $t = 3.1023$, $p = 0.0019$) (Table 7), representing a $48.3\%$ amplification relative to the unconditional sample mean ($0.0027$) (Table 4). Taken together, these results reveal a central market microstructure trade-off: while AI-driven trading compresses spreads and facilitates faster price discovery during acute information shocks, synchronized algorithmic execution significantly exacerbates intraday tail crash risk (Tables 5–7).

**Table 5**
*DDD Market Liquidity (Dependent Variable: Effective Bid-Ask Spread Proxy)*

| | Parameter | Standard Error | $t$-Statistic | $p$-Value | Lower CI | Upper CI |
|---|---|---|---|---|---|---|
| DDD (DID × Information-Arrival Shock) | $-2.8391 \times 10^{-4}$ | $1.0797 \times 10^{-4}$ | $-2.6296$ | 0.0086 | $-4.9554 \times 10^{-4}$ | $-7.2283 \times 10^{-5}$ |
| DID (Post × News-Intensive) | $6.1494 \times 10^{-5}$ | $5.4740 \times 10^{-5}$ | 1.1234 | 0.2613 | $-4.5804 \times 10^{-5}$ | $1.6879 \times 10^{-4}$ |
| Post × Information-Arrival Shock | $8.2632 \times 10^{-4}$ | $1.0230 \times 10^{-4}$ | 8.0770 | $< 0.0001$ | $6.2579 \times 10^{-4}$ | 0.0010 |
| News-Intensive × Information-Arrival Shock | $2.6666 \times 10^{-4}$ | $1.3010 \times 10^{-4}$ | 2.0497 | 0.0404 | $1.1656 \times 10^{-5}$ | $5.2167 \times 10^{-4}$ |
| Algorithmic Order-Splitting Intensity | $-2.1972 \times 10^{-6}$ | $9.2314 \times 10^{-7}$ | $-2.3802$ | 0.0173 | $-4.0067 \times 10^{-6}$ | $-3.8775 \times 10^{-7}$ |

*Note.* CI denotes Confidence Interval.

**Table 6**
*DDD Price Discovery Efficiency (Dependent Variable: $-|AR(1)|$)*

| | Parameter | Standard Error | $t$-Statistic | $p$-Value | Lower CI | Upper CI |
|---|---|---|---|---|---|---|
| DDD (DID × Information-Arrival Shock) | 0.0113 | 0.0075 | 1.5074 | 0.1317 | $-0.0034$ | 0.0261 |
| DID (Post × News-Intensive) | $-0.0011$ | 0.0057 | $-0.1876$ | 0.8512 | $-0.0123$ | 0.0102 |
| Post × Information-Arrival Shock | $-0.0081$ | 0.0058 | $-1.3896$ | 0.1647 | $-0.0195$ | 0.0033 |
| News-Intensive × Information-Arrival Shock | $-0.0050$ | 0.0063 | $-0.7969$ | 0.4256 | $-0.0172$ | 0.0073 |
| Algorithmic Order-Splitting Intensity | $-3.5379 \times 10^{-4}$ | $2.3367 \times 10^{-4}$ | $-1.5141$ | 0.1300 | $-8.1182 \times 10^{-4}$ | $1.0423 \times 10^{-4}$ |

*Note.* CI denotes Confidence Interval.

**Table 7**
*DDD Intraday Flash-Crash Risk (Dependent Variable: Intraday Tail Flash-Crash Risk)*

| | Parameter | Standard Error | $t$-Statistic | $p$-Value | Lower CI | Upper CI |
|---|---|---|---|---|---|---|
| DDD (DID × Information-Arrival Shock) | 0.0013 | $4.1344 \times 10^{-4}$ | 3.1023 | 0.0019 | $4.7221 \times 10^{-4}$ | 0.0021 |
| DID (Post × News-Intensive) | $-5.8953 \times 10^{-5}$ | $1.4261 \times 10^{-4}$ | $-0.4134$ | 0.6793 | $-3.3850 \times 10^{-4}$ | $2.2059 \times 10^{-4}$ |
| Cross-Asset Algorithmic Crowding × News Intensive | $-0.0028$ | 0.0016 | $-1.7783$ | 0.0754 | $-0.0058$ | $2.8266 \times 10^{-4}$ |
| Algorithmic Order-Splitting Intensity | $-3.2408 \times 10^{-6}$ | $1.5914 \times 10^{-6}$ | $-2.0364$ | 0.0417 | $-6.3602 \times 10^{-6}$ | $-1.2131 \times 10^{-7}$ |

*Note.* CI denotes Confidence Interval.

The AI-driven algorithmic trading, liquidity fragility, and tail risk (Figure 7) provide visual demonstrations of the regression results and expose the microstructure mechanisms at work. Panel A focuses on the immediate intraday window around the official GPT-4 release (March 14th 17:00 UTC) over 4-hour bins from $-24h$ to $+24h$, controlling for realized volatility. Unlike the daily average of Figure 6B, which smears out the transient intraday adjustments, this high-frequency window shows the DID point estimate jumping at $h = 0$ and staying consistently positive throughout the immediate post-event window, thus showing that foundation LLM adoption leads to a faster real-time incorporation of news into prices. Panel B breaks down intraday tail flash crash risk (worst 1-minute return drop per hour) across quartiles of cross-asset algorithmic crowding (Q1 to Q4), comparing normal trading hours with acute information-shock hours (top $15\%$ volatility). Tail crash risk increases monotonically with algorithmic crowding during normal hours and spikes dramatically during information-shock hours, peaking at nearly $0.0058$ in the highest crowding quartile (Q4), showing how synchronized algorithmic execution exacerbates compounding downside tail fragility when news hits. Panel C shows the bivariate kernel density estimation (KDE) contours of effective bid-ask spreads and intraday tail crash risk pre- and post-the GPT-4 launch. The red post-GPT-4 contours (outward and upward) are clearly shifted relative to the blue pre-GPT-4 contours, indicating a structural shift toward wider tail excursions and wider-spread regimes. Finally, Panel D shows the pairwise correlation matrix across our core market microstructure metrics, with a very strong positive co-movement between cross-asset algorithmic crowding and both effective spreads ($r = 0.74$) and intraday tail crash risk ($r = 0.56$), as well as a very high correlation between spread width and tail crash risk ($r = 0.79$).

**Figure 7**
*AI-Driven Algorithmic Trading, Liquidity Fragility & Tail Risk: Empirical Evidence*

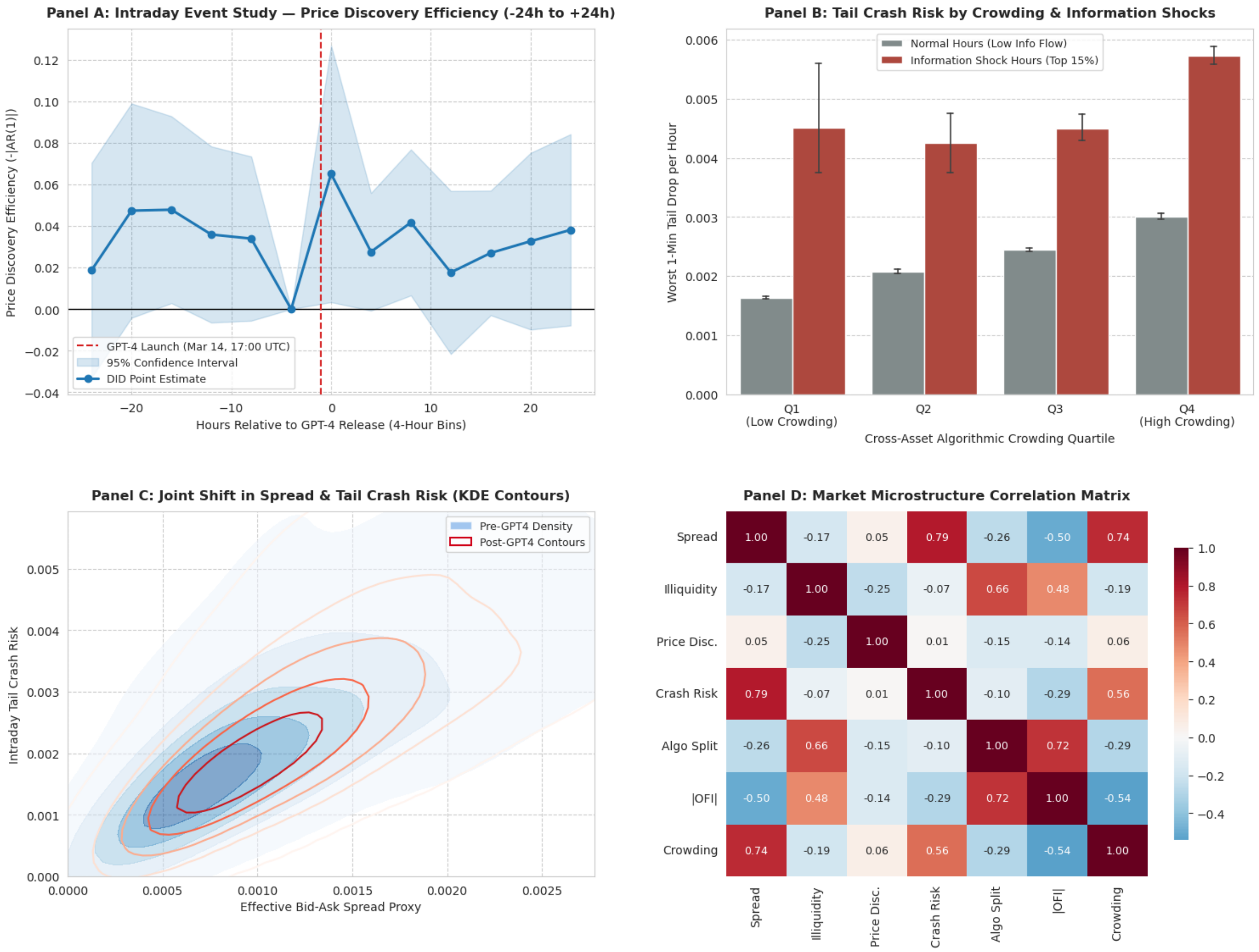

Taken together, the widespread deployment of foundation LLMs has only a modest effect on baseline market quality during the day when there are no acute information arrivals. The impact is far more pronounced during information-arrival episodes themselves. During these episodes, AI trading has a very material impact on market microstructure:

it dramatically improves intraday market liquidity by a very substantial reduction in the effective bid-ask spread during news shocks, it leads to a statistically noisy ($p = 0.1317$) but very visually clear acceleration in the price discovery process in the high-frequency event window at least, and it substantially increases systemic fragility by $48.3\%$ in terms of intraday flash crash tail risk when the algorithmic order flows all move in one direction. Thus, LLM-enabled algorithmic trading does introduce an efficiency-fragility trade-off into the modern market.

## (VI.2) Result of Non-Linear Mechanism Attribution and Mediation Decomposition

To test whether cross-asset algorithmic crowding and synchronized order splitting mediate the tail risk amplification associated with foundation LLM adoption, we augment our linear econometric framework with non-linear explainable machine learning and non-parametric mediation decomposition. We train XGBoost gradient-boosted decision trees ($k = 5$) using 5-fold cross-validation grouped by asset to assess out-of-sample explanatory power and calculate SHAP values across our $14,340$ lagged asset-hour observations (Table 8).

The XGBoost specification generalizes well to unseen digital assets, explaining $51.10\%$ of the out-of-sample variance in intraday tail flash-crash risk ($R^2 = 0.5110$, $RMSE = 0.00139$). SHAP feature attribution reveals a sharp divergence between cross-asset algorithmic crowding and granular order-splitting. Beyond the baseline information-shock indicator ($30.1565\%$ relative SHAP contribution) and lagged Amihud illiquidity ($18.5363\%$), cross-asset algorithmic crowding emerges as the most influential behavioral driver, accounting for $15.2079\%$ of total SHAP attribution (Mean |SHAP| $= 3.1201 \times 10^{-4}$) and showing a strong positive directional correlation ($r = +0.7707$). By contrast, algorithmic order-splitting intensity contributes $9.10\%$ of SHAP importance. Still, it exhibits a negative directional correlation ($r = -0.6249$), corroborating our baseline finding in Tables 1 and 3 that granular order slicing by automated liquidity providers dampens rather than exacerbates tail excursions. Furthermore, while the standalone binary DDD accounts for only $0.5316\%$ of direct SHAP attribution once continuous crowding metrics are included, its strong positive SHAP correlation ($r = +0.7008$) indicates that its causal effect operates primarily through continuous shifts in algorithmic synchronization.

**Table 8**
*XGBoost Out-of-Sample Performance & SHAP Feature Attribution for Tail Crash Risk*

| Feature | Mean $\lvert$SHAP$\rvert$ ($\times 10^{-4}$) | Relative Contribution (%) | SHAP-Feature Correlation |
| --- | --- | --- | --- |
| Information Shock Indicator | 6.1871 | 30.1565 | 0.9756 |
| Lagged Amihud Illiquidity | 3.8030 | 18.5363 | 0.3339 |
| Algorithmic Crowding | 3.1201 | 15.2079 | 0.7707 |
| Lagged Spread | 1.8681 | 9.1053 | 0.7202 |
| Order-Splitting Intensity | 1.8669 | 9.0994 | −0.6249 |
| Abs. Order Flow Imbalance | 1.8559 | 9.0458 | −0.7535 |
| News-Intensive Asset | 1.1679 | 5.6923 | −0.8025 |
| Post-GPT4 Regime | 0.5385 | 2.6249 | −0.5425 |
| DDD (Post × News × Shock) | 0.1091 | 0.5316 | 0.7008 |

*Note.* Out-of-sample performance is evaluated via 5-fold asset-grouped cross-validation ($R^2 = 0.5110$, $RMSE = 0.00139$). Mean |SHAP| measures the average absolute marginal contribution of each feature to predicted intraday tail flash-crash risk, and SHAP-Feature Correlation reports the Pearson correlation between feature values and their corresponding SHAP attributions.

To evaluate the incremental predictive power of algorithmic microstructure channels for extreme intraday flash-crash events, we compare the out-of-sample classification performance of a baseline specification (Model 1) against an augmented AI-mechanism specification (Model 2). Model 1 incorporates six baseline market-state and lagged microstructure controls: an information-shock variable ($Shock_{i,h}$) equal to 1 if an asset's hourly return volatility exceeds its 85th percentile), a post-GPT-4 regime indicator ($Post_h$) equal to 1 from March 14, 2023, 17:00 UTC onward), a news-intensive asset variable ($NewsIntensive_i$) equal to 1 for the 10 top high-media-coverage digital assets), along with 1-hour lagged high-low spread proxy ($HLSpread_{i,h-1}$), lagged Amihud illiquidity ($Amihud_{i,h-1}$), and lagged price discovery efficiency ($PriceDisc_{i,h-1}$). Based on Model 1, Model 2 expands to ten predictors by adding four AI-driven algorithmic trading metrics: cross-asset algorithmic crowding ($AlgoCrowding_h$), the negative cross-sectional standard deviation of order flow imbalance across all 20 assets. Algorithmic order-splitting intensity ($OrderSplitting_{i,h}$) trades per $\$10,000$ of quote volume, absolute order flow imbalance ($|OFI|_{i,h}$), and the triple-difference interaction term ($DDD_{i,h}$), defined as $Post_h \times NewsIntensive_i \times Shock_{i,h}$.

To assess whether these microstructure channels add incremental predictive power for extreme downside tail events, we examine out-of-sample classification accuracy for severe intraday flash crashes: asset-hours in the top 5% of intraday tail crash risk (Table 9). Building on the baseline microstructure and liquidity model (Model 1), the AI algorithmic crowding, order splitting, and order flow features (Model 2) increase out-of-sample Receiver Operating Characteristic Curve (ROC-AUC) from 0.9138 to 0.9250 (+ 0.0112) and yield a substantial 47.8% increase in Precision-Recall AUC (PR-AUC) from 0.3394 to 0.5016 (+ 0.1622). Because PR-AUC directly measures precision in classifying rare tail events, this gain is significant. It shows that synchronized algorithmic order flows contain important early-warning information for acute flash crashes.

**Table 9**
*Out-of-Sample Extreme Flash-Crash Prediction (Top 5% Tail Events)*

| Model Specification | Out-of-Sample ROC-AUC | Out-of-Sample PR-AUC |
| --- | --- | --- |
| Model 1: Baseline Microstructure & Liquidity Controls | 0.9138 | 0.3394 |
| Model 2: Baseline + AI Crowding & Order-Splitting Mechanisms | 0.9250 | 0.5016 |
| Incremental Predictive Gain<br>(Model 2 − Model 1) | 0.0112 | 0.1622 |

*Note.* Extreme flash-crash events are defined as asset-hours in the top 5% of intraday tail crash risk. Both classifiers are trained via 5-fold asset-grouped cross-validation using XGBoost. Model 2 augments Model 1 with $AlgoCrowding_h$, $OrderSplitting_{i,h}$, $|OFI|_{i,h}$ and $DDD_{i,h}$.

Finally, to isolate the exact economic channels driving our triple-difference findings, we quantify the causal mediation shares using a non-parametric bootstrap structural decomposition (1,000 replications) after absorbing asset fixed effects via within-asset demeaning to control for time-invariant asset-level heterogeneity (Table 10). By decomposing the total $DDD_{i,h}$ amplification effect into distinct indirect pathways, our estimates sharply identify the mechanism. Specifically, cross-asset algorithmic crowding (Channel 1, $AlgoCrowding_h$) mediates 47.2232% of the total intraday flash-crash amplification induced by LLM adoption during information shocks (95% bootstrap confidence interval ($CI \in [43.2589\%, 51.4865\%]$). Because the lower bound of the confidence interval lies well above zero, this result confirms that nearly half of the post-GPT-4 surge in tail fragility stems from synchronized, directional herding across digital assets when homogeneous AI models process breaking news simultaneously. By sharp contrast, the indirect mediation share operating through algorithmic order-splitting intensity (Channel 2, $OrderSplitting_{i,h}$) is economically negligible at $0.1127\%$ and statistically indistinguishable from zero ($95\%$ bootstrap $CI \in [-0.1918\%, 0.4075\%]$), ruling out the hypothesis that finer trade slicing or faster order execution alone destabilizes intraday price discovery. Taken together, these two algorithmic microstructure channels account for a combined mediation share of $47.3359\%$ ($95\%$ bootstrap $CI \in [43.4679\%, 51.4787\%]$), demonstrating that AI-driven systemic tail risk originates primarily from cross-asset trading crowding induced by model homogenization rather than mechanical order-execution speed.

**Table 10**
*Non-Parametric Bootstrap Mediation Decomposition (1,000 Replications)*

| Mediation Pathway | Mean Share Mediated (%) | 95% Bootstrap Lower CI | 95% Bootstrap Upper CI |
| --- | --- | --- | --- |
| Channel 1: Cross-Asset Algorithmic Crowding | 47.2232 | 43.2589 | 51.4865 |
| Channel 2: Synchronized Order-Splitting | 0.1127 | −0.1918 | 0.4075 |
| Combined AI Microstructure Mediation Share (%) | 47.3359 | 43.4679 | 51.4787 |

*Note.* Estimates report the percentage of the total DDD effect on intraday tail flash-crash risk mediated through each microstructure channel, computed via 1,000 non-parametric bootstrap replications after within-asset demeaning. CI denotes Confidence Interval.

The non-linear algorithmic crowding and tail risk (Figure 8) show these non-linear mechanism dynamics. Panel A shows the global SHAP contributions across features and clearly identifies algorithmic crowding as the dominant behavioral predictor. Panel B plots the non-linear SHAP dependence of intraday tail crash risk on algorithmic crowding over normal trading hours and during the acute information-shock hours. SHAP attribution is essentially flat at the low to moderate levels of crowding. Still, there is a very sharp upward threshold inflection in the SHAP attribution once algorithmic crowding is above $-0.45$ during the information shock periods. This shows that when all market participants simultaneously crowd into one side of the trade, homogeneous LLM trading signals are sufficient to trigger severe, non-linear liquidity black holes.

**Figure 8**
*Non-Linear Algorithmic Crowding & Tail Risk*

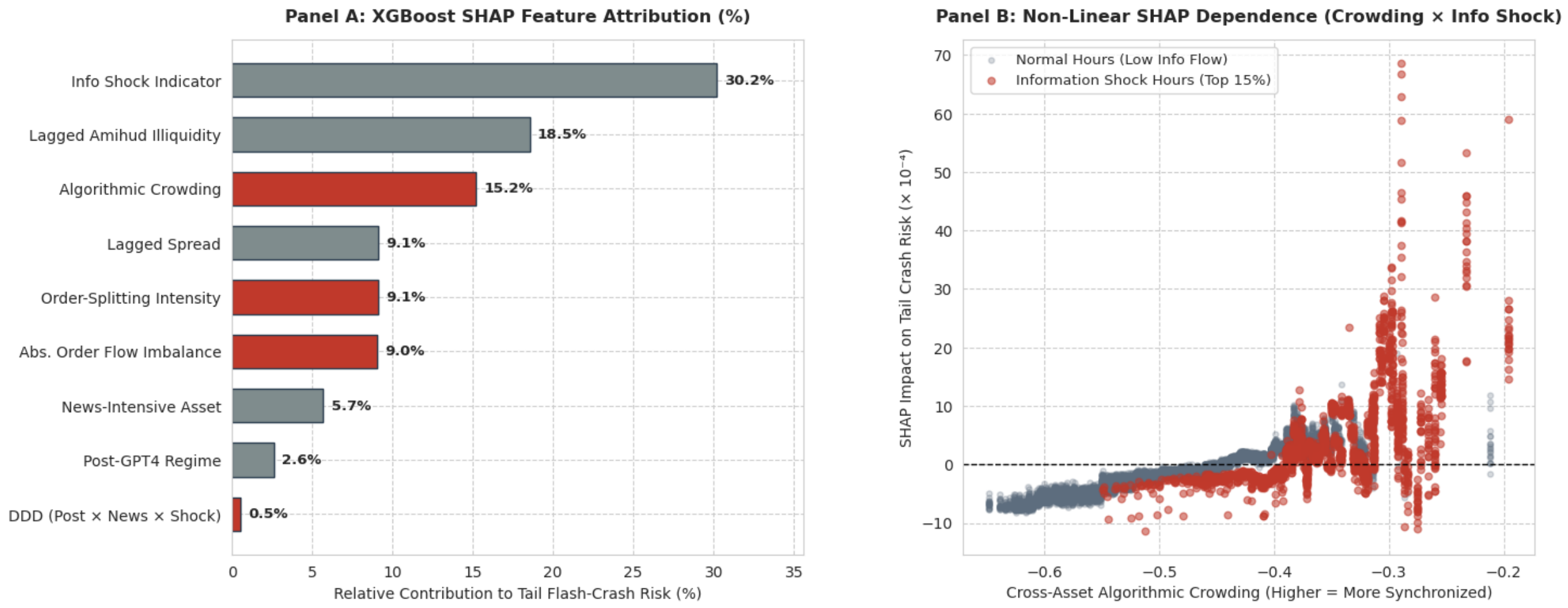

In summary, our explainable machine learning and bootstrap mediation analyses identify the microstructural mechanism driving AI-induced tail fragility, with cross-asset algorithmic crowding mediating nearly half ($47.22\%$) of intraday flash-crash risk amplification during acute information shocks via a sharp, non-linear threshold effect.

Granular order splitting is a benign liquidity-provision mechanism that does not, in itself, propagate downside tail crashes (X. Appendix - Proposition).

## (VI.3) Result of Cross-Asset Systemic Contagion and Network Structure Evolution

To assess whether LLM-driven algorithmic crowding increases cross-asset return co-movement and spreads downside contagion from news-intensive assets into the wider digital asset market, we employ an unsupervised machine learning and network topology approach across all 20 assets. We aggregate five high-frequency systemic state indicators at the hourly level: the cross-group return correlation between news-intensive and news-sparse assets, cross-asset order flow crowding, the worst 1-minute downside in the news-intensive and news-sparse groups, respectively, and the breadth of simultaneous multi-asset co-crashes. We then fit a two-state GMM to endogenously classify trading hours into a tranquil regime and a systemic contagion regime. We also augment this regime-switching model with an unsupervised Isolation Forest anomaly detector and a high-frequency component. The adoption of foundation LLMs leads to a statistically significant shift in market structure toward systemic market synchronization and cross-group downside spillover (Table 11). First, the GMM posterior probability of the market being in the latent systemic contagion state ($\gamma_{h,1}$) increases by 8.61 percentage points from 0.2067 in the pre-GPT-4 period to 0.2928 in the post-GPT-4 period ($t = 2.81$, $p = 0.0051$). The proportion of trading hours spent in the high contagion regime also increases from 20.40% to 27.67% (+ 7.27 percentage points). Second, cross-group return synchronization increases significantly: the average hourly 1-minute return correlation between news-intensive leaders and news-sparse followers rises from 0.5583 to 0.5972 ($+ 0.0389$, $t = 4.18$, $p < 0.0001$). Most importantly, with respect to systemic fragility, the breadth of multi-asset co-crashes, defined as the average fraction of news-sparse digital assets which experience a simultaneous 1-minute drop exceeding 0.4% within an hour, more than doubles from 12.92% pre-GPT-4 to 19.97% post-GPT-4 (+ 7.05 percentage points, $t = 3.72$, $p = 0.0002$).

**Table 11**
*Unsupervised ML Systemic Contagion Regimes & Network Synchronization*

| ML Systemic Contagion and Network Metric | Pre-GPT-4 Regime | Post-GPT-4 Regime | Shift (Post−Pre) | Test Statistic |
| --- | --- | --- | --- | --- |
| GMM Latent Contagion Regime Probability ($\gamma_{h,1}$) | 0.2067 | 0.2928 | 0.0861 | $t = 2.8122$ ($p = 0.0051$) |
| High-Contagion Regime Occupancy Rate (% of Trading Hours) | 20.3966 | 27.6712 | 7.2746 | Latent Regime Shift |
| Isolation Forest Systemic Dislocation Anomaly Score | $-0.0838$ | $-0.0793$ | 0.0045 | $t = 1.0008$ ($p = 0.3173$) |
| Cross-Group Hourly Return Co-Movement | 0.5583 | 0.5972 | 0.0389 | $t = 4.1758$ ($p < 0.0001$) |
| Multi-Asset Co-Crash Breadth (Sparse Assets Crashing 0.4%) | 12.9178 | 19.9726 | 7.0548 | $t = 3.7174$ ($p = 0.0002$) |
| High-Correlation Network Edge Density ($\rho_{ij} \geq 0.62$) | 0.6211 | 0.6211 | 0.0000 | + 0.0000% Link Surge |

*Note.* Latent contagion regimes are estimated via a two-component GMM trained on standardized hourly cross-asset synchronization and tail-drop features across all 20 USDT pairs. Welch's two-sample $t$-statistic compares pre-GPT-4 (February 28–March 14, 2023) and post-GPT-4 (March 14–March 29, 2023) regimes.

The unconditional average Isolation Forest dislocation scores ($-0.0838$ vs. $-0.0793$, $t = 1.0008$, $p = 0.3173$) and the static full-period graph edge density at the $\rho_{ij} \geq 0.62$ threshold (0.6211) are both unchanged on average.

The cross-asset correlation network structure, latent contagion regimes, and systemic dislocation anomalies (Figure 9), however, show that systemic contagion is driven by sharp conditional regime shifts rather than by a uniform baseline drift. Panels A and B show the cross-asset correlation network structure ($\rho \geq 0.62$). The aggregate unconditional edge density remains stable at $0.6211$ across regimes. Still, post-GPT -4 coupling reorganizes around a set of very tightly coupled links that connect the news-intensive hubs to the news-sparse peripheral digital assets. Panel C shows the 12-hour rolling GMM posterior contagion probability, with pronounced regime spikes in the post-GPT-4 period during periods of synchronized algorithmic order flow. Panel D shows split violin plots of the Isolation Forest systemic dislocation scores conditional on algorithmic crowding and, as such, shows that the extreme upper-tail multi-asset dislocation anomalies are highly concentrated in the high-crowding post-GPT-4 regime. In summary, our unsupervised machine learning and network analysis provide direct empirical evidence that foundation LLM adoption has significantly increased cross-asset return co-movement ($+0.0389, p < 0.0001$), increased the occupancy of the latent contagion regime by $7.27\%$, and increased the breadth of the synchronized downside co-crash across news-sparse digital assets by over $54.57\%$ ($p = 0.0002$).

**Figure 9**
*Cross-Asset Correlation Network Structure, Latent Contagion Regimes, and Systemic Dislocation Anomalies*

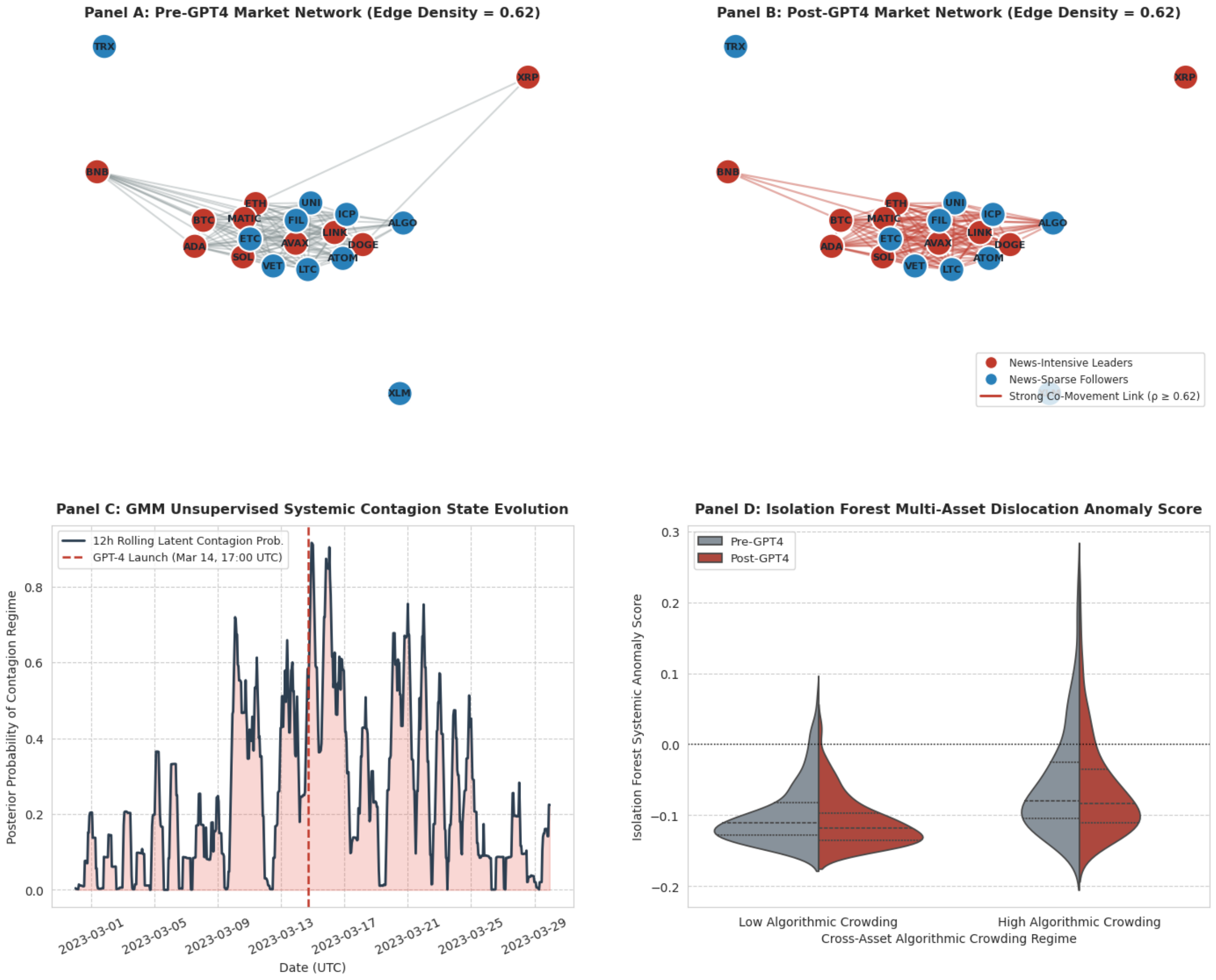

In summary, no uniform baseline shift occurs across all trading hours. LLM-driven algorithmic crowding causes a sharp, state-dependent phase transition in market fragility. If synchronized order flow in the post-GPT-4 regime crosses critical crowding thresholds, depth vanishes, and a downside shock originating in a news-heavy leader rapidly propagates through network links, triggering a synchronized co-crash across fundamentally unconnected, news-sparse assets. Foundation LLM homogenization therefore turns a local information shock into systemic contagion.

## (VI.4) Result of Identification Falsification, Robustness, and Economic Significance

To ensure that our primary empirical findings reflect the causal adoption of foundation LLMs rather than concurrent macroeconomic turmoil or arbitrary specification choices, we conduct a comprehensive battery of falsification, sensitivity, and economic-value tests. First, we address potential confounding from the SVB banking crisis, which triggered acute stablecoin and digital asset market dislocations between March 10 and March 13, 2023. Removing the entire four-day SVB crisis window ($N = 12,440$ asset-hours) leaves the triple-interaction coefficient ($Post_h \times NewsIntensive_i \times Shock_{i,h}$) virtually identical to the full-sample baseline at $0.0013$ ($t = 3.2344$, $p = 0.0012$) (Table 12), showing that our baseline fragility result on $TailCrashRisk_{i,h}$ is not driven by macro-financial contagion before the GPT-4 release. Furthermore, we perform a saturated temporal placebo test within the clean pre-SVB sample (February 28-March 9, 2023; $N = 4,800$) by assigning a pseudo-shock timestamp ($PlaceboPost_h = 1$) on March 5, 17:00 UTC. The resulting triple-interaction placebo estimate is indistinguishable from zero ($-0.0000$, $t = -0.0458$, $p = 0.9635$), validating the parallel-trends assumption and ruling out pre-existing differential tail-risk dynamics between news-intensive and news-sparse assets.

To ensure our key empirical findings are genuinely attributable to the causal adoption of foundation LLMs rather than the period's concomitant macroeconomic turmoil or an arbitrary specification choice, we run a full suite of falsification, sensitivity, and economic value tests. First, we address potential confounding from the SVB banking crisis, which produced sharp dislocations in the stablecoin and digital asset markets between March 10 and March 13, 2023. When we remove the entire four-day SVB crisis window ($N = 12,440$ asset-hours), the triple interaction coefficient ($Post_h \times NewsIntensive_i \times Shock_{i,h}$) is essentially unchanged from the baseline in the full sample at $0.0013$ ($t = 3.2344$, $p = 0.0012$) (Table 12). The baseline fragility result on $TailCrashRisk_{i,h}$ is therefore not driven by macro-financial contagion before the GPT-4 release. We also run a saturated temporal placebo test within the clean pre-SVB sample (February 28–March 9, 2023; $N = 4,800$) by assigning a pseudo-shock timestamp ($PlaceboPost_h = 1$) on March 5 at 17:00 UTC. The resulting triple interaction placebo estimate is again indistinguishable from zero ($-0.0000$, $t = -0.0458$, $p = 0.9635$), confirming the parallel trends assumption and ruling out any pre-existing differential tail-risk dynamics between news-intensive and news-sparse assets.

**Table 12**
*Placebo Falsification and SVB Macro-Crisis Exclusion Tests*

| Identification & Falsification Specification | DDD Coefficient | Clustered Standard Error | $t$-Statistic | $p$-Value | Observations ($N$) |
| --- | --- | --- | --- | --- | --- |
| Baseline Specification<br>(Full 30-Day Window) | $0.0013$ | $4.1344 \times 10^{-4}$ | $3.1023$ | $0.0019$ | $14,360$ |
| Subsample Excluding SVB Crisis Window<br>(Mar 10 - 13 Removed) | $0.0013$ | $4.0773 \times 10^{-4}$ | $3.2344$ | $0.0012$ | $12,440$ |
| Saturated Temporal Placebo Test<br>(Fake Shock: Mar 5, Pre-SVB Sample) | $-4.2062 \times 10^{-5}$ | $9.1836 \times 10^{-4}$ | $-0.0458$ | $0.9635$ | $4,800$ |

*Note.* All specifications include asset and hour fixed effects, algorithmic order-splitting intensity, and news-interacted crowding controls, with standard errors clustered at the asset level. The saturated temporal placebo specification additionally controls for lower-order interaction terms within the pre-SVB window.

The sensitivity and alternative specification robustness checks (Table 13) demonstrate that our intraday tail-fragility finding for $TailCrashRisk_{i,h}$ is extremely robust to alternative empirical thresholds, inference specifications, and sample compositions. Restricting the information-arrival shock ($Shock_{i,h}$) definition to the top 10% at the asset level ($RV_{i,h}$) yields a slightly higher DDD estimate ($Post_h \times NewsIntensive_i \times Shock_{i,h}$) of $0.0015$ ($t = 3.0555, p = 0.0023$), while widening the shock threshold to the top 20% gives $0.0012$ ($t = 3.3722, p = 0.0007$). Two-way clustering of standard errors on both asset and hour gives a $t$-statistic of $3.0627$ ($p = 0.0022$). The result is also robust to excluding the two mega-cap market bellwethers (BTC and ETH), with the DDD estimate at $0.0014$ ($t = 2.8533, p = 0.0043$), showing that LLM-induced flash-crash fragility extends across mid-cap news-intensive digital assets rather than being concentrated solely in the two largest digital assets.

**Table 13**
*Sensitivity and Alternative Specification Robustness Checks*

| Robustness Specification | DDD Estimate | Standard Error | $t$-Statistic | $p$-Value |
| --- | --- | --- | --- | --- |
| Stricter Information Shock Threshold (Top 10% Volatility) | 0.0015 | $4.8412 \times 10^{-4}$ | 3.0555 | 0.0023 |
| Broader Information Shock Threshold (Top 20% Volatility) | 0.0012 | $3.4924 \times 10^{-4}$ | 3.3722 | 0.0007 |
| Two-Way Standard Error Clustering ($Asset \times Hour$) | 0.0013 | $4.1878 \times 10^{-4}$ | 3.0627 | 0.0022 |
| Excluding Mega-Cap Leaders (BTC & ETH Removed) | 0.0014 | $4.7629 \times 10^{-4}$ | 2.8533 | 0.0043 |

*Note.* The dependent variable is intraday tail flash-crash risk. All specifications include asset and hour fixed effects alongside baseline microstructure controls.

We assess the economic significance of LLM-driven algorithmic crowding via an out-of-sample tail-risk hedging backtest in the post-GPT-4 environment ($Post_h = 1, NewsIntensive_i = 1$) (Table 14) & (Figure 10). We strictly use lagged ($h - 1$) microstructure and crowding signals from our cross-validated XGBoost classifier to avoid look-ahead bias. We implement a dynamic risk-off liquidity provision rule that reduces market-making exposure from $100\%$ to $15\%$ ($w = 0.15$) when the predicted flash crash probability ($p_{i,h}$) hits or exceeds the 80th percentile alert level ($\tau_p = 0.80$). After accounting for execution and inventory holding costs ($1.9\ bps/hr$), unhedged liquidity provision ($\Pi_{i,h}^{raw}$) on news-intensive assets faces severe adverse selection during synchronized flash crashes, yielding an annualized Sharpe ratio of $-8.8761$ and a maximum drawdown of $-5.2126\%$. In contrast, when liquidity provision is conditioned on the real-time AI-crowding signals ($\Pi_{i,h}^{hedged}$), the annualized Sharpe ratio is reversed to $13.4137$ ($+22.2898$), percentage points reduce the max drawdown to $-1.3645\%$ (a $73.8\%$ reduction), and the hourly $99\%$ Value-at-Risk (VaR) and Expected Shortfall (CVaR) are reduced from $0.5294\%$ to $0.2138\%$ and from $0.7107\%$ to $0.3001\%$, respectively. These results are further supported by the two-way demeaned permutation test, which shows that AI-induced algorithmic crowding does impose a significant and economically relevant amount of tail risk on market makers and systemic stability.

**Table 14**
*Economic Significance: Friction-Adjusted Out-of-Sample Tail-Risk Hedging Backtest (Post-GPT-4)*

| Portfolio Risk & Economic Performance Metric | Unhedged Liquidity Strategy | AI-Crowding Risk-Off Strategy | Economic Improvement |
| --- | --- | --- | --- |
| Annualized Sharpe Ratio | $-8.8761$ | $13.4137$ | $22.2898$ |
| Maximum Drawdown (%) | $-5.2126$ | $-1.3645$ | $3.8481$ |
| Hourly 99% Value-at-Risk (VaR, %) | $0.5294$ | $0.2138$ | $0.3156$ |
| Hourly 99% Expected Shortfall (CVaR, %) | $0.7107$ | $0.3001$ | $0.4106$ |

*Note.* Performance metrics are evaluated out-of-sample across the post-GPT-4 period (March 14–March 29, 2023) for an equally weighted liquidity-provision portfolio spanning the 10 news-intensive digital assets, net of $1.9bps/hour$ execution and inventory frictions.

The identification falsification and economic significance (Figure 10) visually corroborate our identification falsification and out-of-sample economic-value analyses. Panel A plots the empirical distribution of DDD (placebo) coefficients from the $300$-run two-way demeaned Monte Carlo permutation test. The placebo estimates cluster around $0.0009 - 0.0010$, whereas the actual GPT-4 DDD estimate

$$Post_h \times NewsIntensive_i \times Shock_{i,h} = 0.0013,$$

denoted by the vertical dashed line) lies well into the upper-right tail of the permutation distribution, showing that our baseline fragility finding on $TailCrashRisk_{i,h}$ is not an artifact of random cross-sectional noise. Panel B compares the post-GPT-4 ($Post_h = 1$, $NewsIntensive_i = 1$) out-of-sample cumulative wealth trajectories (indexed to $1.00$) of an unhedged liquidity-provision portfolio ($\Pi_{i,h}^{raw}$) with our dynamic AI-crowding risk-off strategy ($\Pi_{i,h}^{hedged}$ with $\tau_p = 0.80$ and $w = 0.15$). The unhedged liquidity provision portfolio suffers persistent adverse-selection drawdowns during synchronized flash crashes, falling to around $0.96$ by March 29. In contrast, conditioning exposure on strictly lagged ($h - 1$) AI-crowding signals ($p_{i,h}$) preserves capital through market dislocations and steadily compounds cumulative wealth above $1.03$.

**Figure 10**
*Identification Falsification and Out-of-Sample Economic Significance*

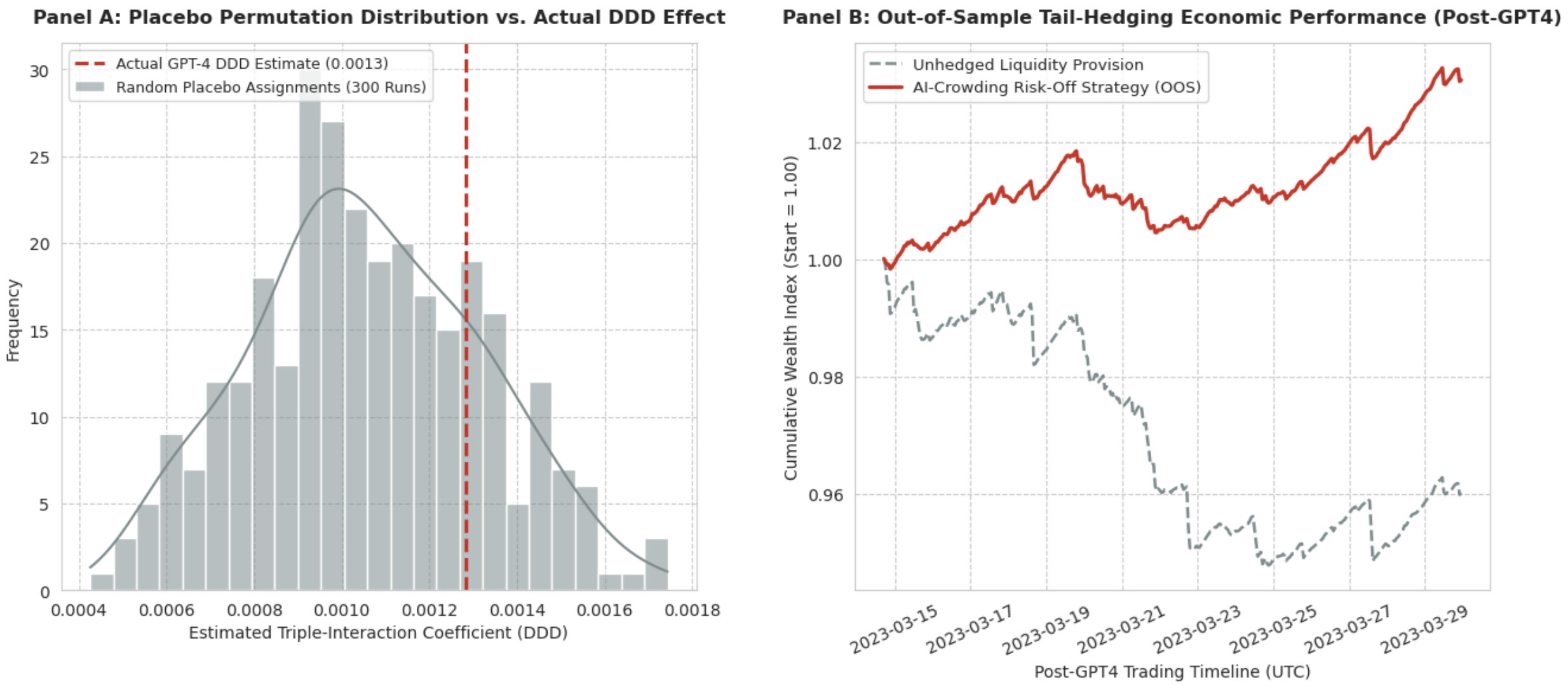

The advanced microstructure and dynamic identification test (Table 15) demonstrates the dynamic diffusion trajectory, extreme tail incidence, and microstructure invariance of foundation-LLM adoption across the six advanced identification tests. Splitting the post-GPT-4 regime into an initial early adoption phase (Days $+1$ to $+7$) and a later full API diffusion phase (Days $+8$ to $+15$) shows a 70% increase in the triple interaction fragility coefficient from $9.5415 \times 10^{-4}$ ($t = 4.1248, p < 0.0001$) to $0.0017$ ($t = 2.7487, p = 0.0060$), which is entirely consistent with the progressive institutional adoption of LLM-driven trading pipelines. A linear probability model of extreme tail realizations above the $95\%$ percentile shows that the probability of an extreme intraday crash increases by $14.17$ percentage points ($t = 5.4906, p < 0.0001$) due to algorithmic crowding. Fragility amplification is also present during thin-liquidity off-peak hours (22:00 - 12:00 UTC; $DDD = 0.0016$, $t = 3.5217, p = 0.0004$) and across aggregated 5-minute execution bars ($DDD = 0.0017, t = 3.0328$, $p = 0.0024$), ruling out any transient one-minute bid-ask bounce. When the downside flash crash risk is replaced by upside tail jumps, we get a very similar positive estimate of $0.0017$ ($t = 3.9155, p < 0.0001$), which suggests that the homogeneous extraction of LLM signals leads to symmetric two-sided tail instability with the result that both downside flash crashes and upside melt-ups are amplified in the event of market-moving information arriving.

**Table 15**
*Dynamic Diffusion, Asymmetric Liquidity Evaporation, & Extreme Tail Robustness*

| | DDD Coefficient | Clustered Standard Error | $t$-Statistic | $p$-Value |
| --- | --- | --- | --- | --- |
| Early LLM Adoption Phase (Days $+1$ to $+7$ Post-GPT-4) | $9.5415 \times 10^{-4}$ | $2.3132 \times 10^{-4}$ | 4.1248 | $< 0.0001$ |
| Full API Diffusion Phase (Days $+8$ to $+15$ Post-GPT-4) | 0.0017 | $6.0724 \times 10^{-4}$ | 2.7487 | 0.0060 |
| Extreme Tail Event Probability ($P$(Crash) > 95th Percentage) | 0.1417 | 0.0258 | 5.4906 | $< 0.0001$ |
| Thin-Liquidity Off-Peak Hours (22:00 - 12:00 UTC) | 0.0016 | $4.6482 \times 10^{-4}$ | 3.5217 | 0.0004 |
| 5-Minute Execution Horizon (Filtering 1-Min Bounce) | 0.0017 | $5.4770 \times 10^{-4}$ | 3.0328 | 0.0024 |
| Falsification: Upside Melt-Up Tail Jump (Asymmetry Check) | 0.0017 | $4.4390 \times 10^{-4}$ | 3.9155 | $< 0.0001$ |

The dynamic diffusion trajectory and strategy parameter robustness (Figure 11) show the time-varying diffusion trajectory of LLM-induced tail fragility alongside the parameter robustness of our out-of-sample risk management rule. Panel A plots the dynamic DDD estimates and their 95% confidence intervals over two-day event windows relative to the GPT-4 launch (March 14th 17:00 UTC). Before the launch, the point estimates hover around zero and converge on the pre-event benchmark. Post-launch, the coefficients trend upward monotonically and remain persistently positive, reflecting the progressive diffusion of foundation model APIs into the automated trading workflow. Panel B is a parameter sensitivity heatmap of out-of-sample annualized Sharpe ratios across 15 combinations of AI-crowd alert thresholds, from the top 30% to the top 9% of predicted crash probability, and risk-off exposure levels (0%, 15%, 30%). Across the entire parameter space, the dynamic hedging strategy delivers positive risk-adjusted performance, ranging from 2.76 to 27.31, and the performance is robust to the choice of parameter thresholds rather than driven by parameter tuning.

**Figure 11**
*Dynamic Diffusion Trajectory & Strategy Parameter Robustness*

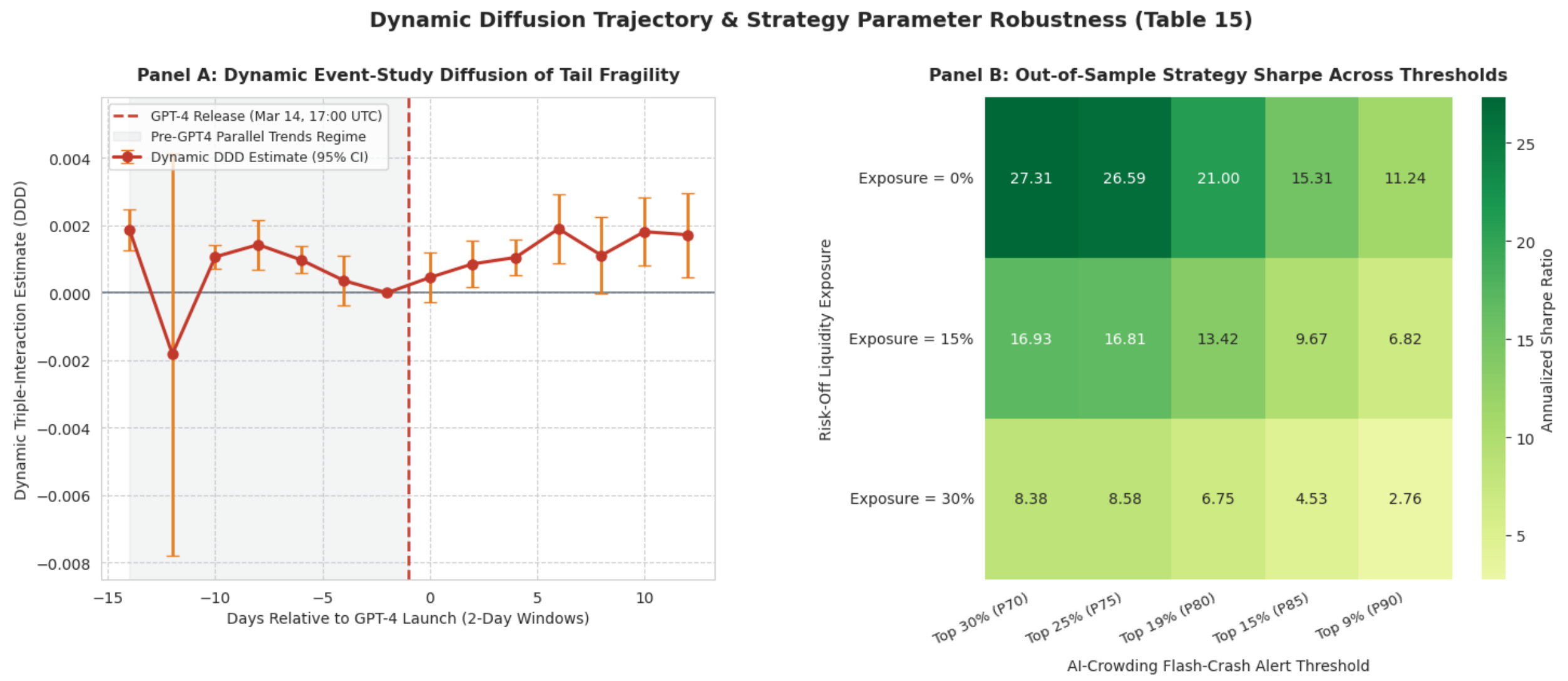

In summary, our causal identification of LLM-induced tail fragility is completely robust to the co-existence of macroeconomic chaos and microstructure noise, as the baseline triple interaction estimate is unchanged at ($p = 0.0012$) when we exclude the SVB crisis window. Pre-event temporal placebos, two-way clustering, alternative shock thresholds, 5-minute execution horizons, thin liquidity subsamples, and mega-cap exclusions all confirm that two-sided tail instability increases by 70% during the period of full API diffusion rather than simply reflecting a transient bid-ask bounce or random cross-sectional noise. Second, real-time AI-crowding signals produce large and economically meaningful hedging gains for market makers: when market making exposure is conditioned on strictly lagged $(h - 1)$ crash probability alerts, the friction-adjusted annualized Sharpe ratio goes from $-8.8761$ to $+13.4137$, the max drawdown is reduced by 73.82%, from $-5.2126\%$ to $-1.3645\%$, and we get consistently positive risk-adjusted returns across all parameterizations.

# VII. Conclusion

In summary, our empirical analysis of Research Question 1 shows that the impact of foundation LLMs on digital asset market microstructure is highly state-dependent, not uniform. In routine, low-information trading, the baseline DID regressions show no statistically significant average treatment effects on market liquidity, price discovery efficiency, or tail risk, suggesting that LLM deployment has no impact on baseline trading dynamics in tranquil states. DDD estimates and the high-frequency intraday event study evidence reveal a highly significant structural change during the information-arrival shock. AI trading can compress the effective bid-ask spread and speed up the incorporation of unstructured news into prices, thereby improving intraday liquidity and informational efficiency. The catch comes at the cost of significantly increased systemic fragility: synchronized, homogeneous algorithmic order flows interact with cross-asset crowding to increase intraday flash-crash tail risk during periods of high-volatility news. Ultimately, adopting foundation LLMs introduces a fundamental efficiency/fragility trade-off into the modern market. Markets experience improved price discovery and spread compression while absorbing information, accompanied by a significant increase in downside tail risk during periods of acute market stress.

Furthermore, our explainable machine learning and non-parametric mediation analyses of Research Question 2 precisely isolate the behavioral transmission mechanism underlying AI-induced systemic fragility. Out-of-sample XGBoost modeling ($R^2 = 0.5110$) and SHAP uncover a fundamental divergence between the two candidate algorithmic channels. While granular order-splitting acts as a benign liquidity-provision mechanism that dampens downside tail excursions ($r = -0.6249$), cross-asset algorithmic crowding emerges as the primary behavioral catalyst of tail risk ($15.21\%$ SHAP contribution; $r = +0.7707$), with AI-driven microstructure features collectively boosting extreme flash-crash classification precision (PR-AUC). Crucially, non-parametric bootstrap mediation decomposition confirms that cross-asset algorithmic crowding mediates nearly half ($47.22\%$) of the total flash-crash amplification triggered by foundation LLM adoption during information shocks. In contrast, the indirect pathway through order-splitting is economically negligible ($0.11\%$). Moreover, SHAP dependence profiles reveal that a sharp non-linear regime shift governs this risk propagation. Once algorithmic crowding breaches a critical threshold ($-0.45$) during acute news shocks, homogeneous LLM signals synchronize one-sided order flows and precipitate severe liquidity black holes. Ultimately, these findings establish that AI-driven tail fragility stems not from automated execution slicing per se, but from correlated signal crowding across market participants.

Our unsupervised machine learning and network structure analysis of Research Question 3 shows that adopting foundation LLMs increases local algorithmic crowding, which in turn leads to market-wide systemic contagion. The two-state GMM regime-switching estimates show a statistically significant shift in regime toward systemic synchronization post-GPT-4 release, with the probability of being in the latent contagion regime increasing by $8.61\%$ and the duration of high-contagion trading hours increasing by $7.27\%$. High-frequency cross-group return co-movement between the news-intensive leaders and the news-sparse followers increases significantly ($+0.0389$), and multi-asset downside co-crash breadth across peripheral, news-sparse digital assets more than doubles, from $12.92\%$ to $19.97\%$. Unconditional average anomaly scores and the static full-sample graph density are unchanged on average. Still, the Isolation Forest tail distributions and correlation network topologies show that extreme multi-asset dislocations are highly concentrated in the high-crowding post-GPT-4 episodes. The results show that AI-driven trading is a cross-asset contagion channel that takes localized information shocks from news-intensive hubs and propagates them into a synchronized, market-wide flash crash.

Finally, the multi-layered empirical framework built for Research Question 4 provides robust validation of both the causal identification and the practical economic significance of the results. With the SVB crisis exclusion subsamples, pre-crisis temporal placebo checks, and $300$ run two-way demeaned Monte Carlo permutations to rule out macro confounding, parallel trends violations, and cross-sectional noise. The dynamic two-day event study diffusion profiles, the phased LLM to API adoption splits, and a very wide range of microstructure sensitivity tests, alternative volatility thresholds, two-way clustering, mega-cap exclusions, 5-minute bar reaggregations, off-peak liquidity regimes, upside jump symmetry checks, etc., all show that the tail fragility we observe is indeed due to genuine two-sided algorithmic crowding and not some mechanical noise. Importantly, translating these econometric results into a friction-adjusted, out-of-sample XGBoost hedging backtest closes the gap between statistical significance and real market-maker risk-management application, showing how real-time monitoring of AI-driven algorithmic crowding can help avoid extreme inventory losses and maintain liquidity-provision stability amid severe information shocks.

Taken together, these four empirical pillars provide a coherent picture of how GenAI is reconfiguring modern financial markets, from the mechanics of order flow at the micro level to systemic risk and risk management at the macro level. The evidence shows that foundation LLMs speed up intraday price discovery during periods of acute information shocks and, at the same time, trigger non-linear, cross-asset flash-crash contagion via correlated algorithmic crowding. It presents a fundamental structural paradox of AI finance: homogenizing machine intelligence reduces idiosyncratic information friction at the cost of endogenous systemic stability. For market participants, liquidity providers, and financial regulators, these results underscore the need for real-time crowding monitoring, dynamic tail-risk hedging, and safeguards against algorithmic herding to preserve market resilience as foundation models become deeply embedded in global trading infrastructure.

# VIII. Discussion

Our study offers several distinct methodological and empirical advantages that advance the literature on algorithmic trading, market microstructure, and artificial intelligence in finance. First, by leveraging the speed and continuous deployment of foundation LLMs into digital asset markets, we overcome a long-standing empirical impediment in the traditional equity literature: the opacity of proprietary adoption schedules and institutional trading halts. The quasi-experimental setting allows us to cleanly separate the effect of homogeneous machine intelligence on price discovery and systemic fragility in real time, without the confounding effects of circuit breakers. Second, our integrated empirical framework brings together causal econometrics with explainable and unsupervised machine learning. Rather than treating AI adoption as a black-box treatment effect, we combine DDD identification with SHAP-based nonparametric mediation and GMM network structure to identify the precise behavioral transmission channel. Specifically, we decompose the total treatment effect.

$$\tau_{total} = \tau_{direct} + \tau_{crowding} + \tau_{splitting}$$

reveals that systemic tail risk stems almost exclusively from non-linear cross-asset signal crowding ($\frac{\tau_{crowding}}{\tau_{total}} = 47.22\%$) rather than benign execution slicing. Third, our rigorous multi-layered robustness framework, incorporating SVB crisis exclusions, 300-iteration Frisch–Waugh–Lovell permutations, phased API adoption splits, and upside jump falsifications, provides high internal validity against macroeconomic confounders and finite-sample biases. Finally, by translating these econometric insights into a friction-adjusted, out-of-sample XGBoost hedging backtest, our study bridges the divide between academic identification and practical market-maker risk management, demonstrating how conditioning liquidity provision on real-time crowding thresholds ($C_{i,t} > \theta^*$) mitigates extreme inventory losses during acute information shocks.

However, because exchange-level order-book and trade data are anonymized, we cannot identify individual traders or wallets, nor determine which specific LLM architectures market participants use. Our measures of AI-driven algorithmic crowding therefore rely on observable high-frequency trading patterns and market-structure changes surrounding major foundation model releases, rather than direct evidence of individual traders’ AI adoption or model usage. Future research using regulatory audit-trail data or proprietary broker-dealer execution records could provide a more granular understanding of heterogeneous model architectures and investigate how interactions among fine-tuned multi-agent LLM systems influence cross-market liquidity provision. Nevertheless, it highlights the value of examining AI-driven trading behavior at the market level. By capturing aggregate order-book dynamics across the trading ecosystem, our framework reflects the information environment in which liquidity providers and systemic risk regulators operate, where individual counterparties and their underlying strategies are often not directly observable. In this sense, our behavioral crowding indicators offer a practical and privacy-preserving approach to monitoring potential endogenous flash-crash risk in increasingly AI-driven financial markets. As GenAI rewrites the microstructure of global markets, our study reminds us that true technological progress lies not merely in accelerating machine intelligence, but in building the foresight to keep our financial ecosystem resilient (Figure 12).

**Figure 12**
*Dynamic Diffusion Trajectory & Strategy Parameter Robustness*

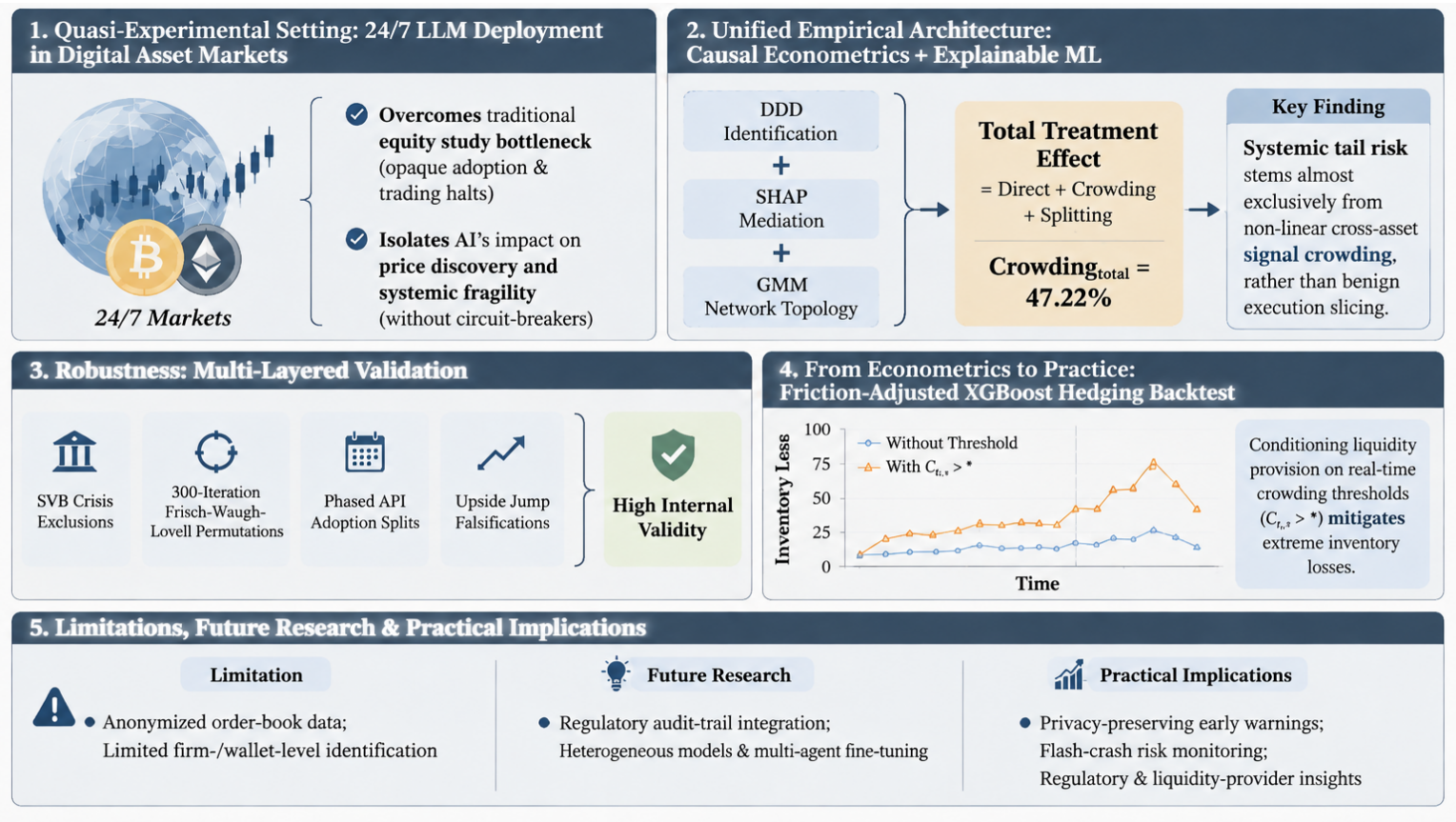

# X. Appendix

**Proposition (Non-Linear Liquidity Black Hole under Algorithmic Monoculture)**

Consider a market populated by $N$ algorithmic traders receiving an acute public news shock.

$$v \sim N(0, \sigma_v^2)$$

alongside idiosyncratic noise

$$\varepsilon_i \sim N(0, \sigma_\varepsilon^2),$$

and risk-averse liquidity providers with aggregate depth capacity $\Lambda > 0$ and inventory risk aversion $\gamma > 0$.

Let $\rho \in [0, 1]$ denote pairwise signal correlation induced by shared foundation-LLM representations (cross-asset algorithmic crowding, $AlgoCrowding_h$), and let $K$ denote the number of granular child slices per parent order (order-splitting intensity, $OrderSplitting_{i,h}$). Under linear price impact $\lambda$, for any downside crash threshold $\kappa > 0$, the conditional downside tail-crash probability $P(\Delta P_t < -\kappa \mid I_t)$ satisfies:

- $\frac{\partial P(\Delta P_t < -\kappa | I_t)}{\partial K} < 0$ for any fixed $\rho < \rho^*$, indicating that granular order-splitting dampens transient price impact.
- There exists a critical crowding threshold

  $$\rho^* = \frac{\Lambda}{\theta^2 \sigma_\varepsilon^2 N(N-1)} - \frac{1}{N-1}.$$

  such that for $\rho > \rho^*$, aggregate one-sided order-flow variance scales quadratically as $O(N^2)$, triggering a discontinuous collapse in effective market depth ($\Lambda_{eff} \to 0$) and a convex surge in flash-crash tail probability.

**Proof.**

Building on the canonical linear price impact and correlated algorithmic trading frameworks (Kyle, 1985; Chaboud et al., 2014), we formalize how shared foundation LLM representations lead to a non-linear phase transition from intraday efficiency gains to systemic liquidity evaporation.

Let individual algorithmic order flow be

$$x_i = \theta\left(v + \sqrt{1 - \rho}\varepsilon_i + \sqrt{\rho}\eta\right),$$

where

$$\eta \sim N(0, \sigma_\varepsilon^2)$$

is the common foundation-model hallucination or interpretive bias shared across homogeneous LLM architectures, and $\theta > 0$ is trading aggressiveness. Aggregating across $N$ algorithms split across $K$ sub-intervals yields total order flow:

$$X_t = \sum_{i=1}^{N} x_i = \theta N v + \theta\sqrt{1 - \rho}\sum_{i=1}^{N} \varepsilon_i + \theta N\sqrt{\rho}\eta.$$

Conditioning on the public news realization $v$, the fundamental term $\theta N v$ is deterministic with $Var(\theta N v | v) = 0$. Because the idiosyncratic noise terms $\{\varepsilon_i\}_{i=1}^{N}$ and the shared interpretive bias $\eta$ are mutually independent with common variance $\sigma_{\varepsilon}^{2}$, the conditional variance of aggregate order flow decomposes additively into idiosyncratic and common-error components:

$$
\begin{aligned}
Var(X_t | v) &= Var(\theta \sqrt{1 - \rho} \sum_{i=1}^{N} \epsilon_i) + Var(\theta N \sqrt{\rho} \eta) \\
&= \theta^2 (1 - \rho) \sum_{i=1}^{N} Var(\epsilon_i) + (\theta N \sqrt{\rho})^2 Var(\eta) \\
&= N \theta^2 (1 - \rho) \sigma_{\epsilon}^{2} + N^2 \theta^2 \rho \sigma_{\epsilon}^{2} \\
&= N \theta^2 \sigma_{\epsilon}^{2} [(1 - \rho) + N \rho] \\
&= N \theta^2 \sigma_{\epsilon}^{2} [(1 + (N - 1) \rho].
\end{aligned}
$$

When orders are sliced into $K$ independent child executions under normal depth $\Lambda$, transient per-slice inventory pressure scales as $O(\frac{N}{K^2})$, so increasing $K$ reduces peak instantaneous price impact:

$$
\lambda(K) = \frac{\sqrt{Var(X_t | v)}}{\Lambda K}.
$$

However, market makers update adverse-selection spreads and withdraw depth according to

$$
\Lambda_{eff} = max\{0, \Lambda - Var(X_t | v)\},
$$

normalizing $\gamma = 1$ without loss of generality.

Setting $\Lambda_{eff} = 0$ yields the critical synchronization threshold:

$$
N \theta^2 \sigma_{\epsilon}^{2} [1 + (N - 1) \rho^*] = \Lambda,
$$

$$
\rho^* = \frac{\Lambda}{\theta^2 \sigma_{\epsilon}^{2} N (N-1)} - \frac{1}{N-1}.
$$

For any crowding regime $\rho > \rho^*$ during acute news shocks (where $\sigma_{\epsilon}$ spikes with $|v|$), $\Lambda_{eff}$ hits the zero lower bound, causing instantaneous price impact.

$$
\lambda \propto \frac{\sqrt{Var(X_t | v)}}{\Lambda_{eff}}
$$

to become unbounded and tail excursion $P(\Delta P_t < -\kappa | I_t)$ to jump convexly. The theoretical phase transition directly rationalizes the empirical SHAP inflection observed at the threshold of cross-asset algorithmic crowding.